\documentclass[aip,apl,amsmath,amssymb,reprint]{revtex4-2}

\usepackage[english]{babel}
\usepackage[utf8]{inputenc}
\usepackage[colorlinks,citecolor=blue,linkcolor=blue]{hyperref}
\usepackage{graphicx}	
\usepackage{bm}	
\usepackage{txfonts} 	
\usepackage{upgreek}
\usepackage{xcolor}
\usepackage[pagewise]{lineno}
\usepackage{braket}

\newcommand* {\vek}[1]{{\bm{\mathrm{#1}}}}

\newcommand* {\kk}{\vek{k}}

\newcommand* {\LnN}{\textit{Ln}N} 
\DeclareMathOperator{\trace}{tr}

\makeatletter
\def\@email#1#2{%
 \endgroup
 \patchcmd{\titleblock@produce}
  {\frontmatter@RRAPformat}
  {\frontmatter@RRAPformat{\produce@RRAP{*#1\href{mailto:#2}{#2}}}\frontmatter@RRAPformat}
  {}{}
}%
\makeatother

\graphicspath{{./}{./Figs/}{./Figures-DFT/}}

\begin{document}

\title{Systematic band-structure parameterization for the lanthanide-nitride series:
Magnetism, spin-orbit coupling, and strain}

\author{K. Kneisel}
\affiliation{MacDiarmid Institute, School of Chemical and Physical Sciences, Victoria
University of Wellington, PO Box 600, Wellington 6140, New Zealand}

\author{R. Rizzon-Pallia}
\affiliation{\'Ecole Polytechnique, Institut Polytechnique de Paris, 91128 Palaiseau
Cedex, France}

\author{E. X. M. Trewick}
\affiliation{MacDiarmid Institute, School of Chemical and Physical Sciences, Victoria
University of Wellington, PO Box 600, Wellington 6140, New Zealand}

\author{F. Natali}
\affiliation{MacDiarmid Institute, School of Chemical and Physical Sciences, Victoria
University of Wellington, PO Box 600, Wellington 6140, New Zealand}

\author{R. Winkler}
\affiliation{Department of Physics, Northern Illinois University, DeKalb, Illinois 60115,
USA}
\affiliation{Materials Science Division, Argonne National Laboratory, Lemont, Illinois
60439, USA}

\author{U. Z\"ulicke}
\email{uli.zuelicke@vuw.ac.nz}
\affiliation{MacDiarmid Institute, School of Chemical and Physical Sciences, Victoria
University of Wellington, PO Box 600, Wellington 6140, New Zealand}

\date{\today}

\begin{abstract}
The lanthanide nitrides are a versatile materials class, comprising intrinsic ferromagnetic
semiconductors with the potential to also exhibit topological phases and triplet superconductivity.
Their use in cutting-edge technologies such as cryogenic electronics and spintronics is anticipated.
Here we provide a currently missing key instrument to support the
rapid and accurate design of advanced lanthanide-nitride structures and devices: a carefully
curated set of effective conduction- and valence-band-structure models, together with a
comprehensive collection of material-parameter values for these models. Systematic trends for
parameter variations across the series are identified and physically motivated, highlighting crucial
differences between the properties of lanthanide nitrides and conventional (zinc-blende)
semiconductors. We demonstrate how the effective Hamiltonians provide deeper insight into
the interplay of magnetism, spin-orbit coupling and mechanical strain, thus opening up
possibilities for efficient tailoring of materials properties. As an example, specific directions of
the magnetization are matched to distinctive features in the spin-resolved valence bands, thus
enabling spectroscopic determination of the easy axis. Harnessing the compendium of
lanthanide-nitride band-structure parameterizations provided here for accurate descriptions of
heterostructures, superlattices, and alloys will boost progress towards utilizing these in
cutting-edge electronic and optical applications.
\end{abstract}

\maketitle

\section{Introduction}

The lanthanide nitrides are a series of binary-metal-nitride materials \LnN{} where
\textit{Ln} is one of the 15 lanthanide elements from La ($Z = 57$) to Lu ($Z = 71$).
Their versatile physical properties and prospects for useful applications have been
attracting great interest.\cite{Duan2007, Natali2013, HolmesHewett2025, Ambacher2026}
Most of the \LnN{}s are intrinsic ferromagnetic semiconductors,\cite{Natali2013} with
some species also proposed to exhibit complex phases such as triplet
superconductivity,\cite{Anton2016} topological band crossings,\cite{Kim2018} and
multipolar order.\cite{Iwahara2022, Pourovskii2025} Initially explored for their tunable
electronic and magnetic properties\cite{Natali2013} suggesting possible use as materials
for spintronics,\cite{Bader2010} the \LnN{}s are also currently envisioned to serve as key
ingredients in cryogenic electronics\cite{HolmesHewett2025} and ammonia
catalysis.\cite{Chan2020}

To enable correct interpretation of experimental observations and optimization of
potential applications, a detailed understanding of the \LnN{} electronic band structure
is required. With significant progress being made to address complications arising from a
partially filled $4f$ shell, density-functional theory (DFT) calculations have been successfully
applied to this materials class.\cite{Aerts2004, Larson2007, Mitra2008, Petit2010, 
Cheiwchanchamnangij2015, Galler2022} Computational approaches are now widely used as
tools for materials exploration,\cite{Giannozzi2009, Giannozzi2017} providing a wealth of
data to compare with measurements.

In contrast, effective-Hamiltonian descriptions of the \LnN{} band structure are currently
lacking. Given the power and versatility that envelope-function theories have had in
shaping progress of traditional semiconductor physics,\cite{Bir1974, Suzuki1974, 
Trebin1979, IvchenkoBook, Vurgaftman2001, Vurgaftman2003, Yu2010, Gawarecki2022}
this is becoming a serious omission that is hindering a broader and more efficient application
of the \LnN{}s in electronics and beyond. To fill this crucial gap, we present a comprehensive
and systematic parameterization of the \LnN-series band structure in terms of a minimal set
of parameters describing the lowest conduction band and the highest valence band. The
effective Hamiltonians incorporate effects of intrinsic ferromagnetism, spin-orbit coupling and strain. Clear
trends are observed for model-parameter variation across the \LnN{} series, whose microscopic
origin should be clarified by further detailed theoretical investigation. Similarities and differences
between conventional (III-V or II-VI) semiconductors and the \LnN{}s are discussed.

The remainder of this article is organized as follows. In Sec.~\ref{sec:effModel}, we
introduce minimal effective Hamiltonians for the lowest conduction band and for
the upper-most valence band of the \LnN{}s. The utility of such models for describing
key physical properties is demonstrated. Parameters entering the effective Hamiltonians
are determined by fitting to DFT band dispersions. We present illustrative
results in Sec.~\ref{sec:results}, revealing trends across the entire series.
Conclusions and an outlook on further applications of our results are provided in
Sec.~\ref{sec:concl}. Details of the DFT calculations and fitting procedures are
described in Sec.~\ref{sec:methods}. Numerical values for all band parameters are
tabulated in the Supplementary Material. Also provided as part of the
Supplementary Material are the calculated spin-resolved band structures of the
\LnN{} materials that differ from previous results\cite{Larson2007} due to a
refined treatment of the $4f$ electrons and DFT parameterizations based on more
recent robust experimental band-gap values.

\begin{figure*}[t]
\includegraphics[height=7.9cm]{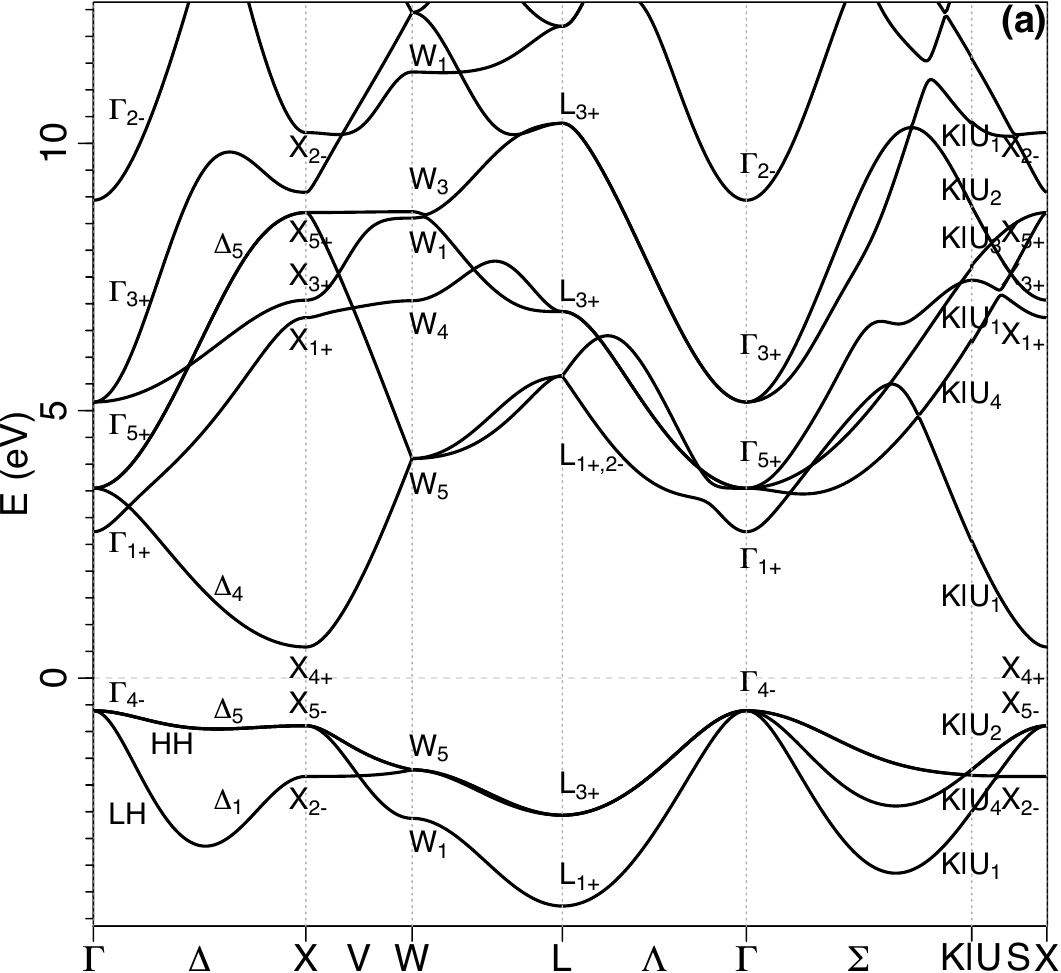}\hfill
\includegraphics[height=8cm]{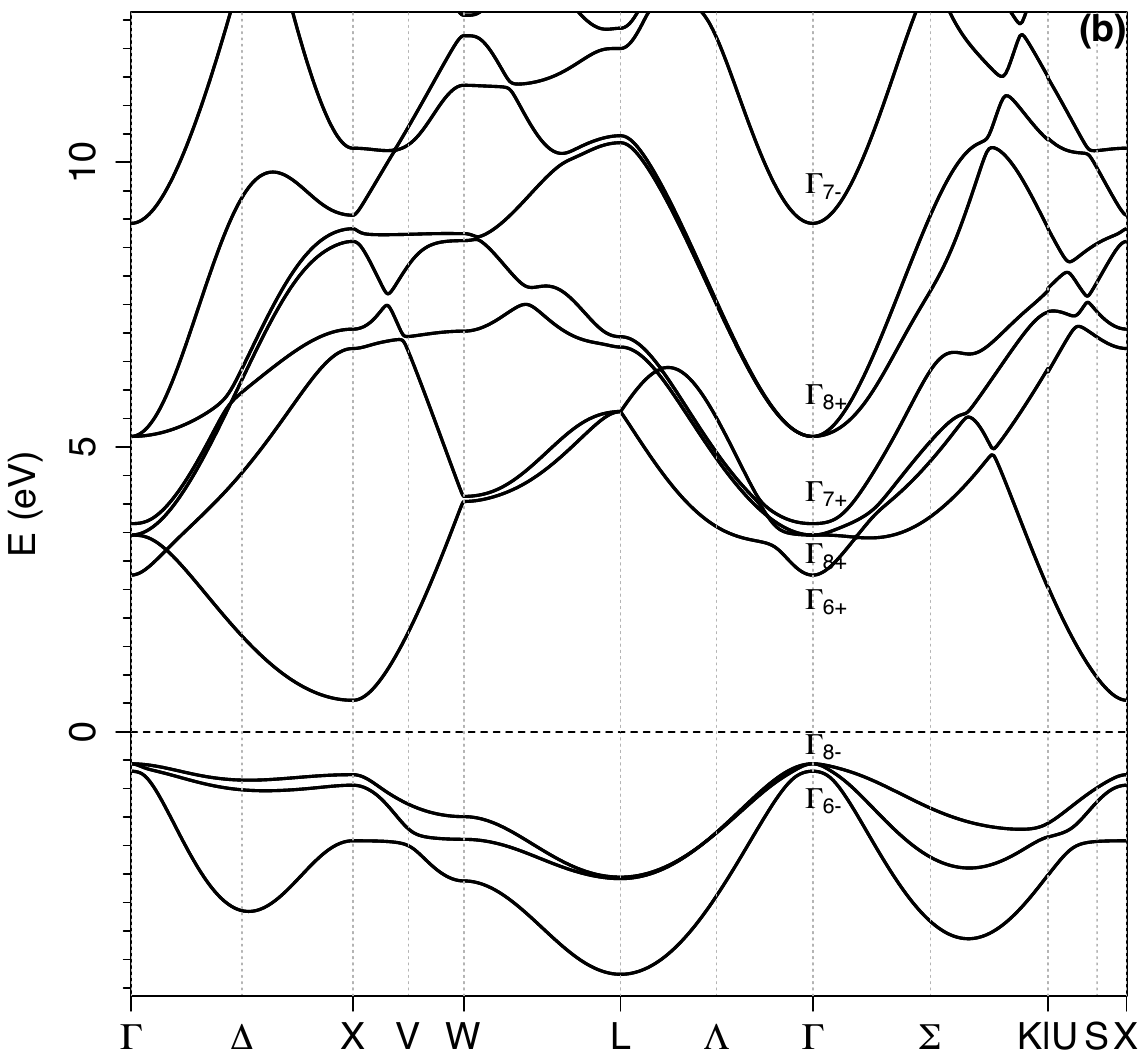}
\caption{\label{fig:GdN_IR}%
Electronic band structure of paramagnetic GdN, calculated using DFT with $4f$ electrons
in the core. (a) [(b)] shows the result without [with] spin-orbit coupling included. Band edges
at high-symmetry points are labeled by corresponding irreducible representations. Heavy-hole
(HH) and light-hole (LH) valence-band branches are also indicated.}
\end{figure*}

\begin{figure}[b]
\includegraphics[width=\linewidth]{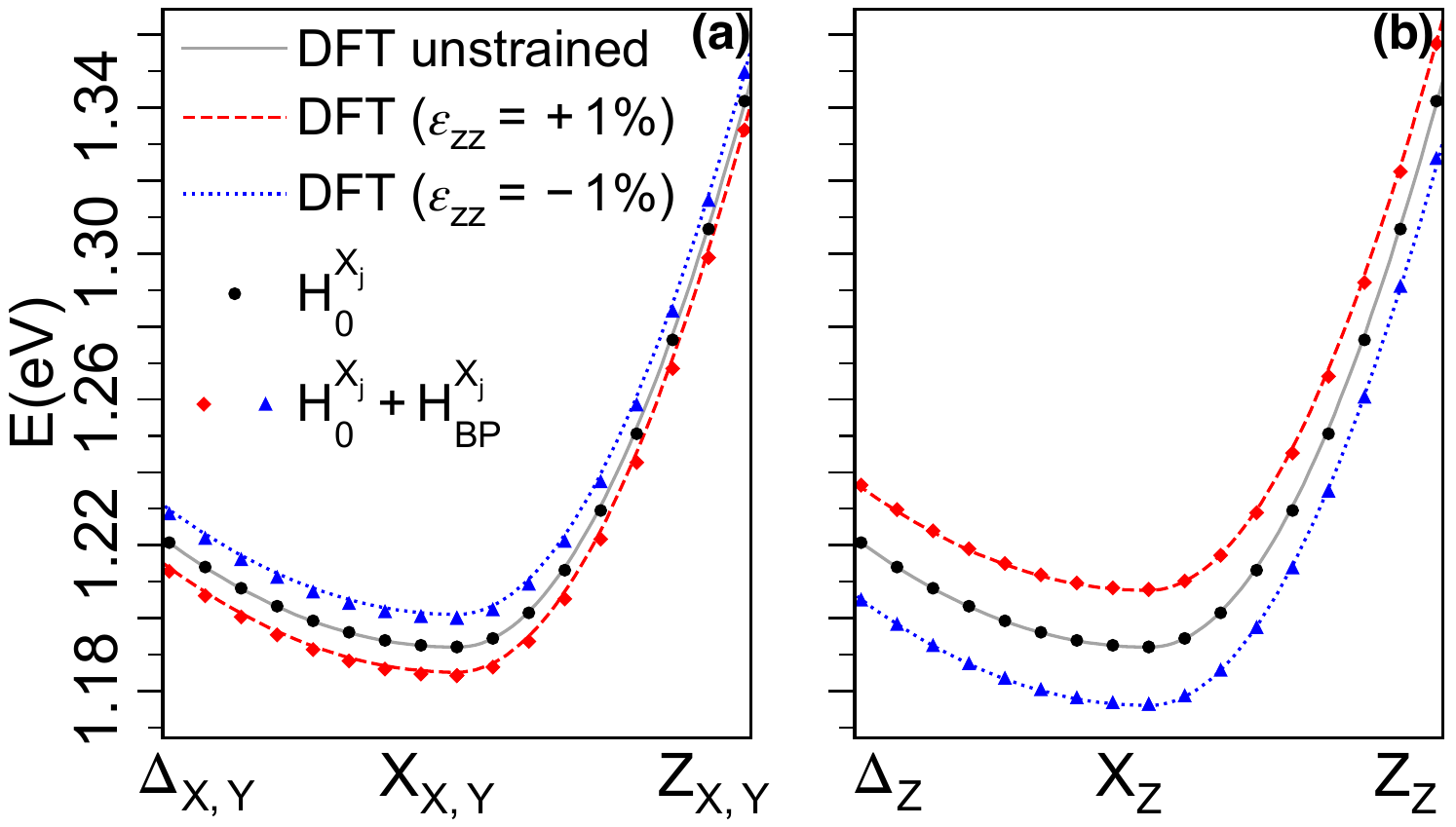}
\caption{\label{fig:GdN_CBM}%
Shifts of X-valley conduction bands in GdN under volume-preserving uniaxial strain applied in [001]
direction. The curves indicate DFT band dispersions ($4f$ electrons in the core, no
spin-orbit coupling). Symbols are obtained from diagonalizing the effective conduction-band
Hamiltonian (\ref{eq:XmodHam}) with $\Delta_\mathrm{xc}^\mathrm{X} =0$ and GdN material parameters,
assuming $\epsilon_{xx} = \epsilon_{yy} = -\tfrac12 \epsilon_{zz}$. Dashed red (dotted blue) curves
and red diamonds (blue triangles) are for $\epsilon_{zz} = +1$\% ($-1$\%). For such a strain
configuration, the dispersions of the X$_x$ and X$_y$ valleys [shown in (a)] remain degenerate
and shift by half the magnitude, and in opposite direction, compared to the dispersion of the X$_z$
valley [shown in (b)]. For these plots, $E=0$ corresponds to the top of the unstrained material's
valence band at $\Gamma$ so that the conduction-band minimum coincides with the
strain-renormalized indirect $\Gamma$-X band gap [Eq.~(\ref{eq:unistrainEGX})].}
\end{figure}

\section{Effective band-structure Hamiltonians}
\label{sec:effModel}

The \LnN{}s crystallize in the cubic rock-salt structure (space group $Fm\overline{3}m$,
no.\ 225), which belongs to the crystal class $O_h$. As a representative example,
Fig.~\ref{fig:GdN_IR} shows the band structure of paramagnetic GdN, which is considered
the prototypical \LnN{} because of its position in the middle of the series, with a half-filled $f$
shell leading to a large atomic spin ($7/2$) and high Curie temperature ($70\,$K). Band
edges at high-symmetry points are labeled in Fig.~\ref{fig:GdN_IR} by their corresponding
irreducible representations. Without spin-orbit coupling, the lowest conduction band has
X$_{4+}$ symmetry, and the highest valence band has $\Gamma_{4-}$ symmetry. The
indirect $\Gamma$-X fundamental gap is a feature of almost all \LnN{}s. The only
exceptions are LaN and PrN, which have a direct fundamental band gap at the X point,
as well as CeN, which is gapless.  The rock-salt structure contains space inversion as a symmetry element.  Therefore, the band structure of \LnN{}s is two-fold
spin degenerate in the entire Brillouin zone even with finite spin-orbit coupling.

Seven out of the 13 \LnN{}s made from an \textit{Ln} atom with a partially filled $4f$
shell have been experimentally observed to be ferromagnetic below Curie temperatures
$T_\mathrm{c}$ that are typically in the range of 10 -- 70\,K.\cite{Natali2013, HolmesHewett2025}
DFT calculations predict a nonzero exchange splitting in 12 of
these,\cite{Larson2007} with gapless CeN being the exception.

In the following, we focus specifically on models applicable to the X$_{4+}$ and
$\Gamma_{4-}$ bands. The effect of ferromagnetism is incorporated via a phenomenological
mean-field approach. We present the effective Hamiltonians governing electronic
degrees of freedom and their interaction with external physical stimuli such as
mechanical strain. Selected features of band dispersions are discussed to illustrate
the utility of effective-Hamiltonian descriptions. For simplicity, the top of the valence band in the
unstrained paramagnetic material will be taken as the $E=0$ reference point from now on.

\begin{figure*}[t]
\includegraphics[height=6.5cm]{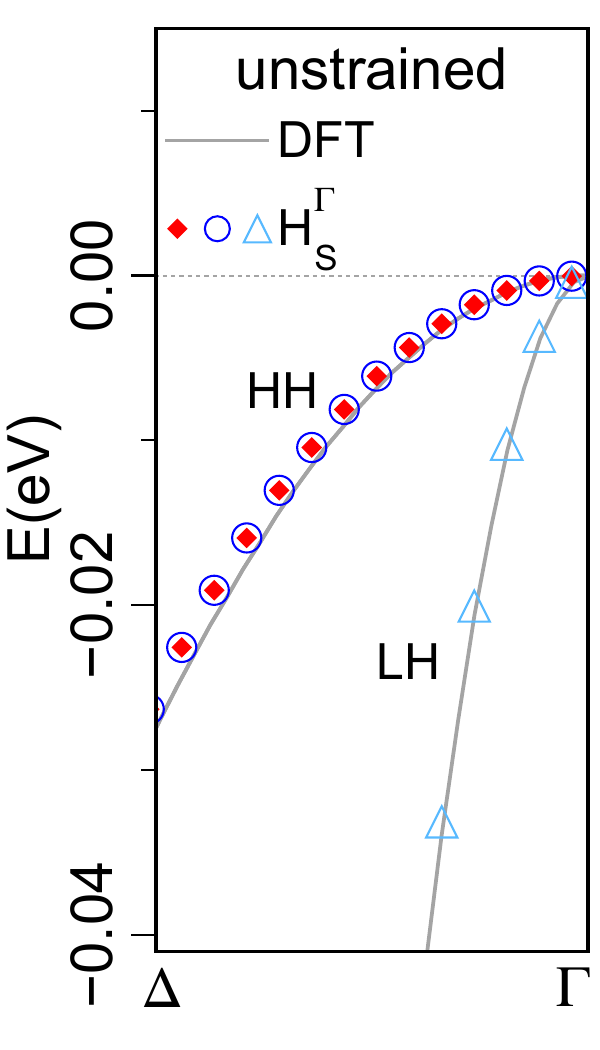}\hfill
\includegraphics[height=6.5cm]{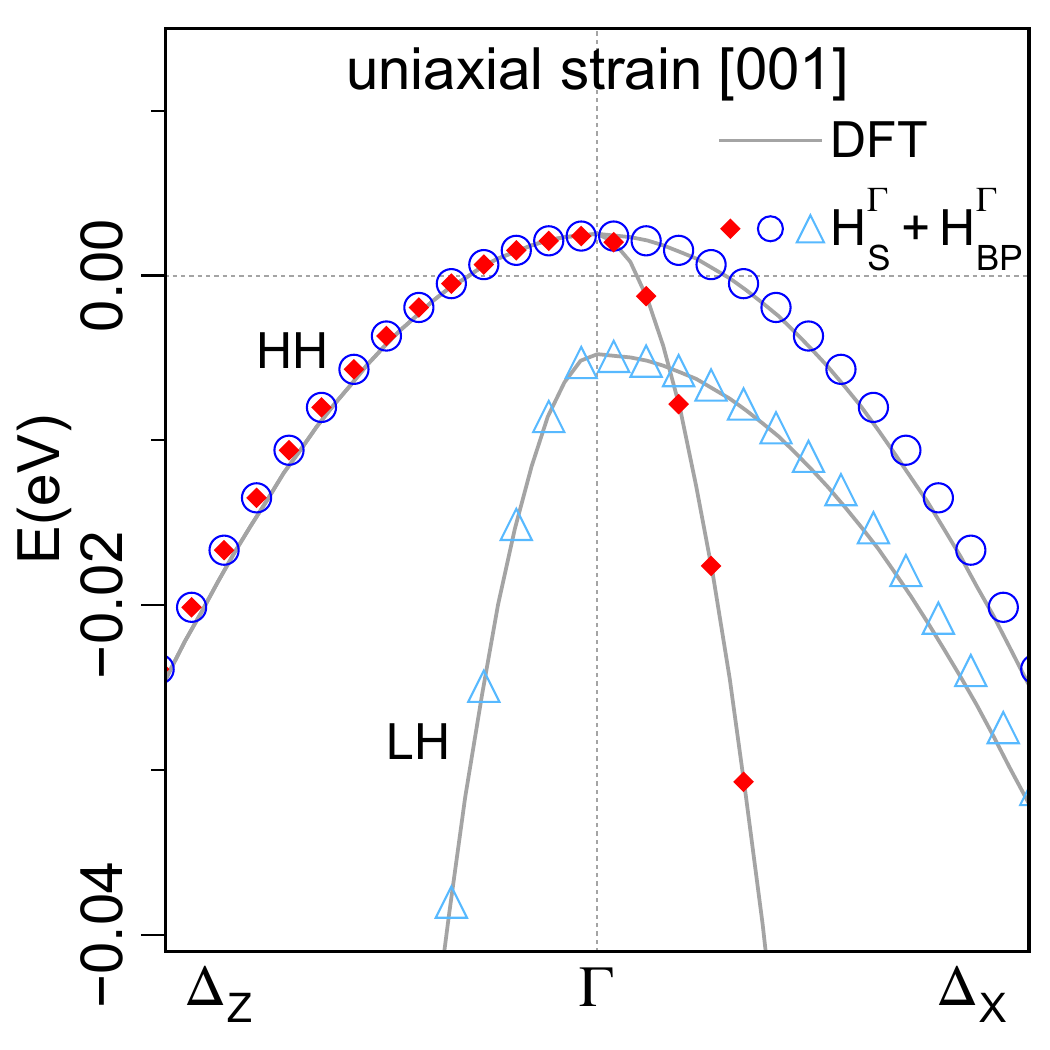}\hfill
\includegraphics[height=6.5cm]{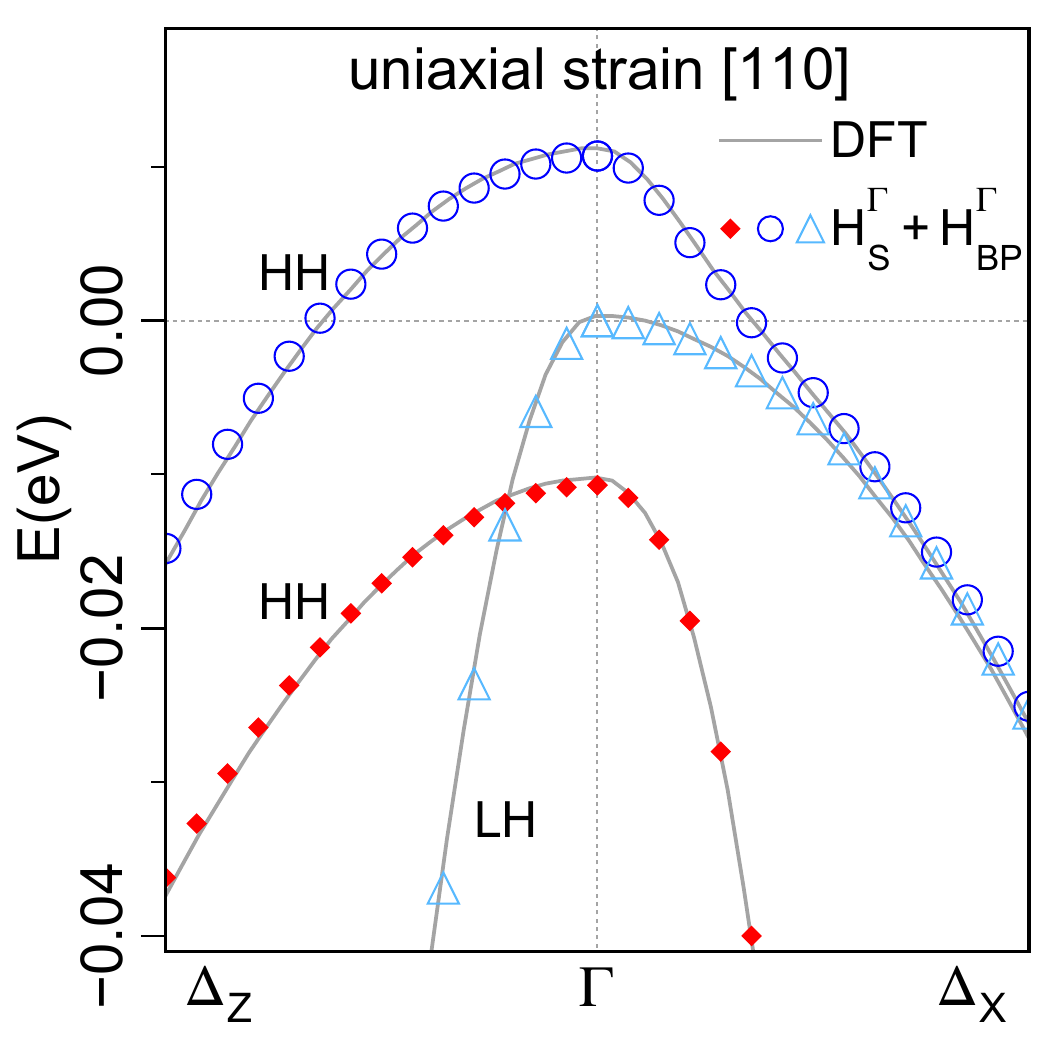}
\caption{\label{fig:GdN_S_BP}%
Valence-band dispersions of the $\Gamma_{4+}$ valence band in
GdN. (a) Unstrained system. Away from $\Gamma$, dispersions in any
$\Delta_j$ direction split into a doubly degenerate heavy-hole (HH)
band and a nondegenerate light-hole (LH) band, with HH (LH) states
corresponding to $M_J=\pm 1$ ($M_J=0$) states with quantization axis
parallel to $\Delta_j$. (b) Lifting of the HH-LH degeneracy at
$\Gamma$ by volume-preserving uniaxial strain in [001] (i.e., $z$)
direction. Here $\epsilon_{zz} = +0.1$\%. For the dispersion in
$\Delta_z$ direction, $\kk$ is parallel to the strain direction and
eigenstates have pure HH ($M_J=\pm 1$) or LH ($M_J=0$) character as
indicated, including at the band edge. For finite $\kk \parallel
\Delta_x$, the LH branch is weakly dispersing, while the HH branch
splits into a weakly and a strongly dispersing branch.  (c) HH and
LH dispersions under uniaxial strain in [110] direction with
$\epsilon_{xy}=0.25$\%. Here the band edge is fully split. In all
panels, solid gray curves are DFT band dispersions ($4f$
electrons in the core, no spin-orbit coupling). Symbols are obtained
from diagonalizing $\mathcal{H}_\mathrm{S}^{\Gamma} +
\mathcal{H}_\mathrm{BP}^{\Gamma}$ with GdN material parameters,
assuming also $\epsilon_{xx} = \epsilon_{yy} = -\tfrac12
\epsilon_{zz}$ [for results in (b)], $\epsilon_{xy}=\epsilon_{yx}$
being the only nonzero strain-tensor elements [for results in (c)].}
\end{figure*}

\subsection{Conduction band}

Near the X point of the Brillouin zone,
the X$_{4+}$ conduction band of paramagnetic \LnN{}s has a two-fold spin degeneracy
and a three-fold valley degeneracy. The latter arises from the equivalence of the X$_x$,
X$_y$ and X$_z$ points in the Brillouin zone. The effective Hamiltonian describing
the X$_{4+}$ conduction-band electrons has the general form\cite{Bir1974}
\begin{subequations}
\begin{align}\label{eq:XmodHam}
\mathcal{H}^\mathrm{X} &= \sum_{j=x,y,z} \left[ \mathcal{H}^{\mathrm{X}_j}_0(\kk)
\, \sigma_0 + \mathcal{H}^{\mathrm{X}_j}_\mathrm{BP}(\epsilon)\, \sigma_0 +
\mathcal{H}^{\mathrm{X}_j}_\mathrm{xc} \right] \,\, , \\ \label{eq:XeffMass}
\mathcal{H}^{\mathrm{X}_j}_0(\kk) &= E_\mathrm{g}^{\Gamma\text{-}\mathrm{X}} +
\frac{\hbar^2}{2 m_\Delta}\, k_j^2 + \frac{\hbar^2}{2 m_\perp} \left(\kk^2 - k_j^2\right)
\,\, , \\ \label{eq:X_BP}
\mathcal{H}^{\mathrm{X}_j}_\mathrm{BP}(\epsilon) &= a\,\epsilon_{jj} + b \left[
\trace (\epsilon) - \epsilon_{jj}\right]\,\, , \\
\mathcal{H}^{\mathrm{X}_j}_\mathrm{xc} &= 
\tfrac12\Delta_\mathrm{xc}^\mathrm{X}\, \vek{\hat{m}} \cdot\vek{\sigma}
\,\, .
\end{align}
\end{subequations}
Here $E_\mathrm{g}^{\Gamma\text{-}\mathrm{X}}$ is the energy of the
conduction-band edge measured from the top of the valence band at
$\Gamma$ in the unstrained material, $\kk\equiv(k_x, k_y, k_z)$ is
the Bloch-electron crystal momentum measured from the X point,
$\epsilon$ is the rank-2 strain tensor, $\vek{\sigma} \equiv
(\sigma_x, \sigma_y, \sigma_z)$ denotes the vector of Pauli spin
matrices, and $\sigma_0 = \openone_{2\times 2}$ is the identity
matrix in spin space. 
Ferromagnetic \LnN{}s possess a macroscopic mean spin density
$\braket{\vek{S}}$.  Its local exchange coupling to the
conduction-band electrons gives rise to an exchange splitting
$\Delta_\mathrm{xc}^\mathrm{X} = 2 I \, |\braket{\vek{S}}|$,
where $I$ is the exchange integral.  The orientation of the
resulting magnetization density is given by the unit vector
$\vek{\hat{m}}$.

There are four basic material parameters in the effective
conduction-band Hamiltonian: the longitudinal effective mass
$m_\Delta$ associated with the band dispersion in the $\Delta$
direction, the transverse effective mass $m_\perp$ applying equally
to the dispersion in V and S direction,\cite{misc-ZS} and the two
deformation potentials $a$ and $b$.  We determine these four
parameters across the \LnN{} series by fits to DFT
conduction-band dispersions.

A characteristic feature of the conduction band described by the
effective Hamiltonian $\mathcal{H}^\mathrm{X}$ is the tunability of
the valley degeneracy by means of strain, which can be utilized for,
e.g., tailoring transport properties.\cite{Shayegan2006}
Figure~\ref{fig:GdN_CBM} illustrates the lifting of valley
degeneracy in the \LnN{} conduction band by volume-preserving
uniaxial strain in the [001] direction.

\begin{figure*}[t]
\includegraphics[height=5cm]{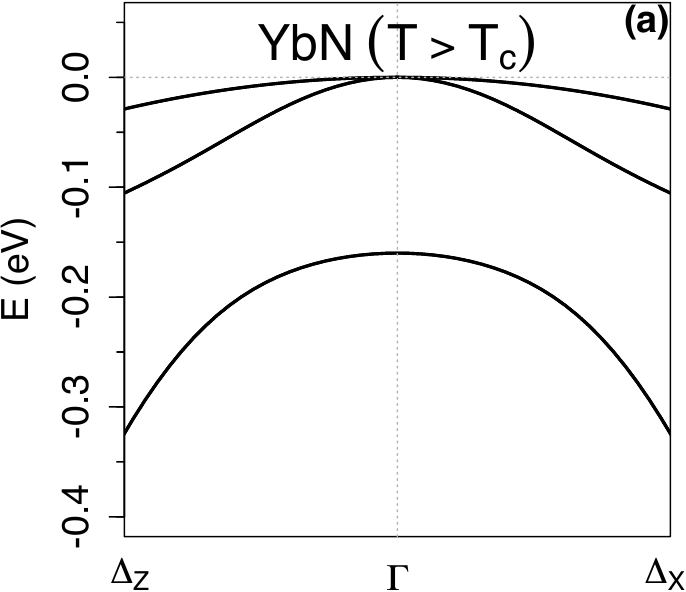}
\hfill\includegraphics[height=5cm]{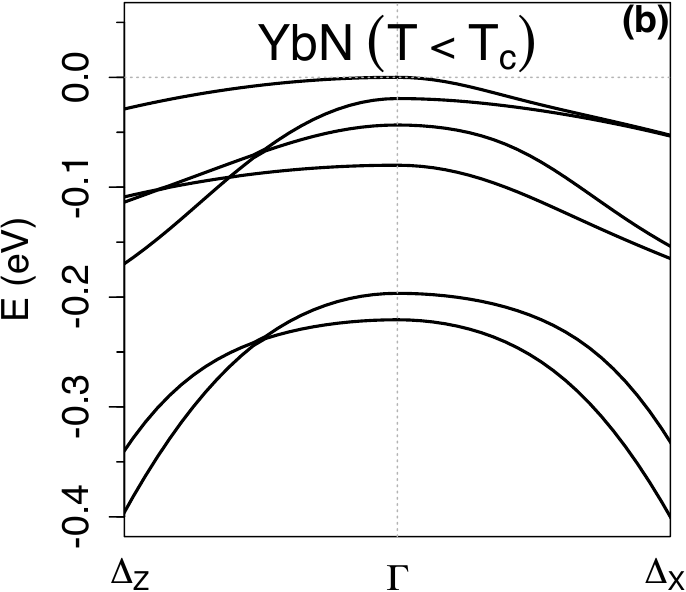}
\hfill\includegraphics[height=5cm]{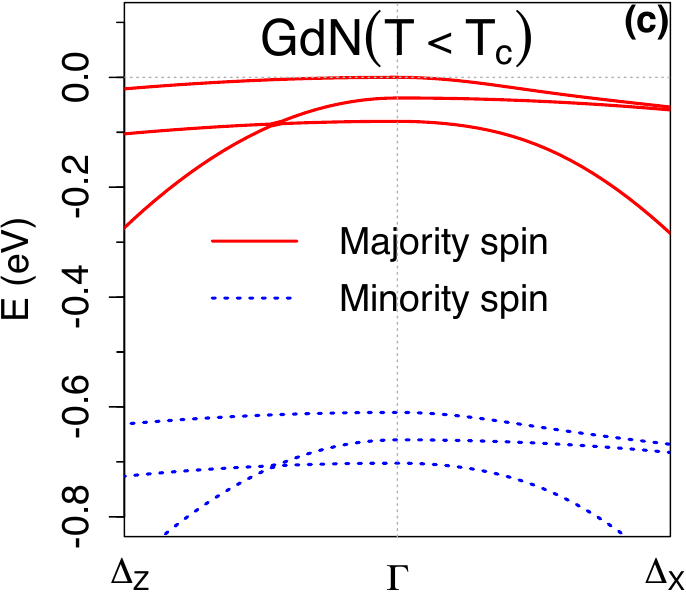}
\caption{\label{fig:XCvsSO}%
Interplay between spin-orbit coupling and exchange splitting in the \LnN{}
valence-band structure. (a) The valence band of paramagnetic YbN consists
of two-fold-degenerate spin-$\tfrac32$ HH and LH bands on top of a spin-$\tfrac12$
split-off band. (b) In the magnetic phase, YbN still exhibits an exchange-split
spin-$\tfrac32$ quadruplet well-separated from the exchange-split spin-orbit
split-off band. (c) Quenching of spin-orbit coupling in ferromagnetic GdN
leads to the reorganisation of valence bands into three majority-spin bands
clearly separated from three minority-spin bands. Results shown here are
obtained by diagonalizing the effective valance-band Hamiltonian (\ref{eq:H_K})
for YbN and GdN material parameters, respectively, and assuming $\vek{\hat{m}}
=\vek{\hat{z}}$ in the magnetic phase.}
\end{figure*}

\subsection{Valence band}

Ignoring spin-orbit coupling, at the $\Gamma$ point of the Brillouin
zone the topmost $\Gamma_{4+}$ valence band of paramagnetic \LnN{}
has a two-fold spin degeneracy and a three-fold orbital
degeneracy. The latter can be parameterized in terms of an effective
orbital angular momentum $J=1$ degree of freedom whose Cartesian
components can be represented via $3\times 3$ matrices
$\vek{J}\equiv (J_x, J_y, J_z)$.\cite{Shockley1950, Luttinger1956}
Incorporating effects of strain,\cite{Bir1974} spin-orbit
coupling,\cite{Luttinger1956, Kane1956, Winkler2003} and a
mean-field treatment of ferromagnetism,\cite{Kossut1988} the
effective Hamiltonian for the top-most valence band near the
$\Gamma$ point in cubic semiconductors acquires the
form\cite{IvchenkoBook, Winkler2003}
\begin{subequations}
\label{eq:H}
\begin{align}\label{eq:H_K}
\mathcal{H}^{\Gamma} &= \left[ \mathcal{H}_\mathrm{S}^{\Gamma}(\kk) +
\mathcal{H}_\mathrm{BP}^{\Gamma}(\epsilon)\right]\sigma_0 +
\mathcal{H}_\mathrm{SO}^{\Gamma}(\vek{\sigma}) + \mathcal{H}^{\Gamma}_\mathrm{xc}
(\vek{\sigma})\,\, , \\
\label{eq:H_S}
\mathcal{H}_\mathrm{S}^{\Gamma} (\kk) &= -\frac{\hbar^2}{2m_0}\Big\{ \gamma_1 \kk^2
- 6\gamma_2\left[ \left( J_x^2 - \tfrac13\,\vek{J}^2\right) k_x^2 + \mathrm{cp}
\right] \nonumber \\ & \hspace{2.1cm}- 12\gamma_3\left[ \{J_x,J_y\}\{k_x,k_y\}
+ \mathrm{cp} \right] \Big\} \,\, ,\\
\label{eq:H_BP}
\mathcal{H}_\mathrm{BP}^{\Gamma} (\epsilon) &= D_d\,\trace (\epsilon)
+ 2 D_u\left[\left(J_x^2 - \tfrac13 \vek{J}^2\right)\epsilon_{xx} +
\mathrm{cp} \right] \nonumber \\ &\hspace{2.8cm}+ 4 D_u'\left[\{J_x,J_y\}\,
\epsilon_{xy} + \mathrm{cp} \right] \,\, ,\\
\label{eq:H_SO}
\mathcal{H}_\mathrm{SO}^{\Gamma} (\vek{\sigma}) &= \tfrac13 \Delta_0 \, \vek{J} \cdot \vek{\sigma}\,\, , \\
\label{eq:H_xc}
\mathcal{H}^{\Gamma}_\mathrm{xc} (\vek{\sigma}) &= 
\tfrac12\Delta_\mathrm{xc}^\Gamma\, \vek{\hat{m}} \cdot \vek{\sigma}
\,\openone_{3\times 3} \,\, .
\end{align}
\end{subequations}
Here $m_0$ denotes the electron mass in vacuum, `cp' subsumes terms
with cyclically permuted Cartesian components, and
$\{A, B\} \equiv \tfrac12( A B + B A)$. 

In the effective Hamiltonian (\ref{eq:H}), the wave vector
dependence is modeled by the so-called Shockley Hamiltonian
$\mathcal{H}_\mathrm{S}^{\Gamma}(\kk)$ [Eq.\ (\ref{eq:H_S}),
Ref.~\onlinecite{Shockley1950}] that reflects the cubic crystal
symmetry via warped energy surfaces.
A characteristic feature of the valence band is the lifting of the
three-fold orbital degeneracy at finite wave vector $\kk$ away from
$\Gamma$.  The branch with a weak dispersion is often called
heavy-hole (HH), while the branch with a stronger dispersion is called
light-hole (LH).\cite{Winkler2003} Taking the quantization axis of
angular momentum in the direction of the wave vector, HH states have
$M_J=\pm 1$, whereas LH states have $M_J=0$.\cite{misc:HH-LH}
Figure~\ref{fig:GdN_S_BP}(a) shows the emerging pattern of HH and LH
band dispersions for the high-symmetry $\Delta$ direction.

The effect of built-in or external strain on the valence-band
structure can be accounted for via the Bir-Pikus strain Hamiltonian
$\mathcal{H}_\mathrm{BP}^{\Gamma}$ [Eq.~(\ref{eq:H_BP}),
Ref.~\onlinecite{Bir1974}].  Uniaxial strain introduces a
quantization axis for the effective angular momentum $J=1$ that
lifts the three-fold orbital degeneracy already at the $\Gamma$
point.  For finite wave vectors $\kk$, this effect competes with the
quantization axis introduced by $\kk$.  For small wave vectors $\kk$
relevant for weakly $p$-doped materials, it is common to designate
the energy bands with $M_J=0$ as LH, and the energy bands with
$M_J=\pm 1$ as HH, though this terminology then reflects the
dispersion in the direction of uniaxial strain, whereas
perpendicular to that direction, the dispersion is opposite, i.e.,
the HH surface has a large curvature, whereas the LH surface has a
small curvature.\cite{misc:HH-LH} This behavior gives rise to level
crossings and anticrossings for finite wave vectors.
Figures~\ref{fig:GdN_S_BP}(b) and \ref{fig:GdN_S_BP}(c) illustrate
the rich patterns exhibited by HH and LH bands under different types
of strain.  From an experimental perspective, these patterns are
realized, e.g., via uniaxial stress applied in [001] direction
[Fig.~\ref{fig:GdN_S_BP}(b)] and [110] direction
[Fig.~\ref{fig:GdN_S_BP}(c)].\cite{Trebin1979}

Spin-orbit coupling is taken into account by
$\mathcal{H}_\mathrm{SO}^{\Gamma} (\vek{\sigma})$ [Eq.\
(\ref{eq:H_SO}), Ref.~\onlinecite{Kane1956}].  It lifts the sixfold
valence-band degeneracy at the $\Gamma$ point, yielding an effective
spin-$\tfrac32$ quadruplet separated by the spin-orbit gap $\Delta_0$
from a split-off effective spin-$\tfrac12$ doublet.\cite{Kane1956,
Winkler2003, Yu2010, misc:HH-LH} See Fig.~\ref{fig:XCvsSO}(a)
for an illustration.

In ferromagnetic \LnN{}s, i.e., for temperatures $T<T_\mathrm{c}$, an
interesting competition occurs between
the spin-orbit-coupling term $\mathcal{H}_\mathrm{SO}^{\Gamma}$
[Eq.~(\ref{eq:H_SO})] and the exchange splitting
$\mathcal{H}^{\Gamma}_\mathrm{xc}$ [Eq.~(\ref{eq:H_xc})]. In the
limit where strong exchange splitting quenches the effect of
spin-orbit-coupling, the quadruplet-doublet structure is completely
reorganized into three majority and three minority spin bands that
are separately clustered together.  Most ferromagnetic \LnN{}s are
in this quenched limit, unlike conventional dilute magnetic
semiconductors.\cite{Abolfath2001} Figure~\ref{fig:XCvsSO}
juxtaposes the band dispersions for GdN (quenched) and YbN
(spin-orbit dominated). It is one of the key advantages of the
effective Hamiltonians presented in this work to be able to treat
the subtle interplay of spin-orbit coupling, exchange splitting, and
strain-induced effects in a transparent way.\cite{Trebin1979}

The effective Hamiltonian $\mathcal{H}^{\Gamma}$ contains seven
basic material parameters: three Luttinger
parameters\cite{Luttinger1956} $\gamma_1$, $\gamma_2$, $\gamma_3$,
three deformation potentials\cite{Bir1974} $D_d$, $D_u$,
$D_u^\prime$, and the spin-orbit gap\cite{Kane1956} $\Delta_0$. All
of these are determined by fitting the DFT valence-band
dispersions for the paramagnetic \LnN{} materials ($4f$ electrons
wrapped in the core). For simplicity, we have assumed an isotropic
exchange coupling with unit vector $\vek{\hat{m}}$ that ignores
higher-order effects which break the cubic symmetry. The magnitude
$\Delta_\mathrm{xc}^\Gamma$ of the exchange splitting is extracted
from the energy splitting between majority and minority valence-band
states at the $\Gamma$ point in the DFT band structure
with $4f$ electrons in valence.

\section{Band parameters for the lanthanide nitride series}
\label{sec:results}

Systematic trends are observed for material parameters entering the
conduction- and valence-band effective Hamiltonians across the entire
\LnN{} series.  In the following, we illustrate these trends and
discuss aspects of their physical origin.  Numerical values
for all parameters are provided in the Supplementary Material.

\subsection{Band gaps}

\begin{figure}[t]
\includegraphics[width=0.49\linewidth]{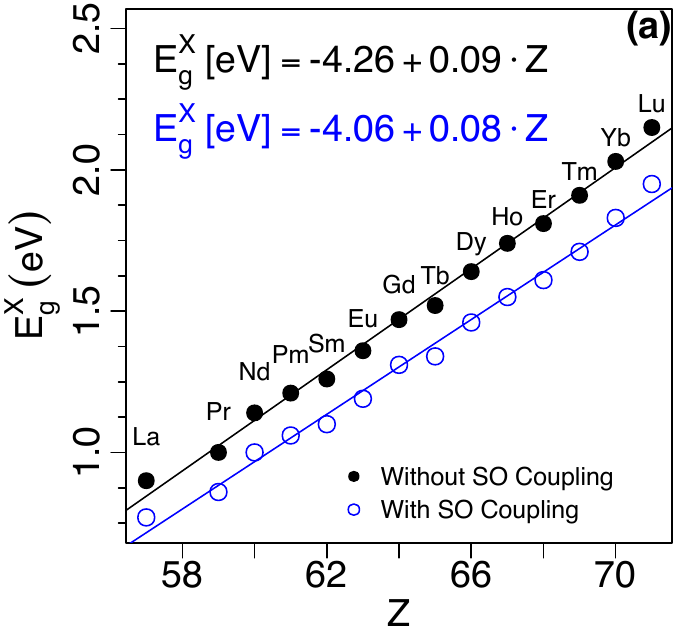}\hfill
\includegraphics[width=0.49\linewidth]{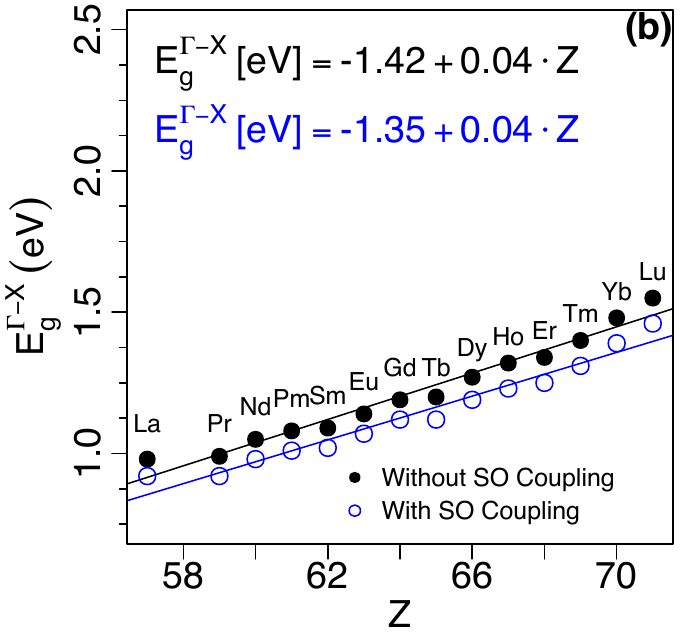}
\caption{\label{fig:bandgaps}%
Variation of (a) the X-point energy gap $E_\mathrm{g}^\mathrm{X}$ and (b) the
indirect $\Gamma$-X gap $E_\mathrm{g}^{\Gamma\text{-}\mathrm{X}}$ across
the \LnN{} series\cite{misc-excl} in the paramagnetic phase. Solid black (open blue)
circles indicate values extracted from DFT calculations where $4f$ electrons are
in the core and without (with) spin-orbit coupling included. Lines and formulas
represent linear fits to the corresponding data points.}
\end{figure}

Figure~\ref{fig:bandgaps} shows the X-point energy gap
$E_\mathrm{g}^\mathrm{X}$ and the indirect $\Gamma$-X gap
$E_\mathrm{g}^{\Gamma\text{-}\mathrm{X}}$ across the \LnN{} series,
both without and with spin-orbit coupling included.  We observe the
generic trend that the gaps $E_\mathrm{g}^\mathrm{X}$ and $\Gamma$-X
gap $E_\mathrm{g}^{\Gamma\text{-}\mathrm{X}}$ increase with atomic
number $Z$.\cite{misc-excl} Inclusion of spin-orbit coupling
systematically reduces these band gaps.

Across the \LnN{} materials, increasing band gaps are correlated
with smaller lattice constants, which is the same basic trend
exhibited by the conventional zinc-blende
nitrides.\cite{Vurgaftman2003} However, \LnN{}s with larger $Z$ have
smaller lattice constant and larger gaps, whereas zinc-blende
nitrides show the opposite trend.  The origin of this difference is
the lanthanide contraction, i.e., the monotonous reduction in ionic
radius across the series.\cite{Natali2013}

\subsection{Conduction-band effective-mass anisotropy}

\begin{figure}[t]
\includegraphics[height=4cm]{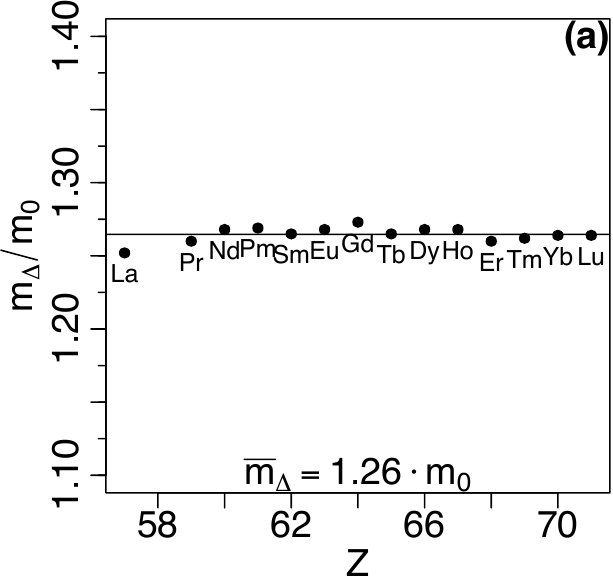}\hfill
\includegraphics[height=4cm]{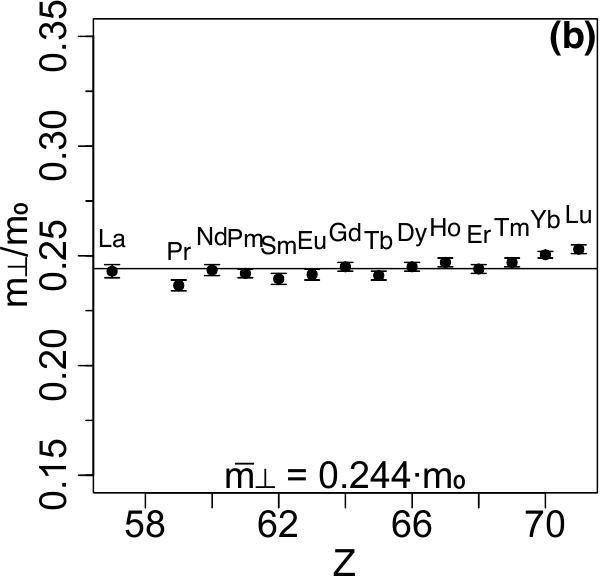}
\caption{\label{fig:CB_mass}%
(a) Longitudinal and (b) transverse conduction-band effective masses at the X point are
approximately constant for the \LnN{}s.\cite{misc-excl} Values are obtained from parabolic
fits to DFT band structures ($4f$ electrons in the core, no spin-orbit coupling).
$m_0$ denotes the electron mass in vacuum. Horizontal lines and formulas indicate the
average of corresponding data points.}
\end{figure}

There is negligible variation for the longitudinal effective mass
$m_\Delta$ of the conduction band at the X~point [see
Fig.~\ref{fig:CB_mass}(a)].  The significantly smaller values for the
transverse mass $m_\perp$ show a slight trend of increasing with
atomic number $Z$ [Fig.~\ref{fig:CB_mass}(b)]. For practical
purposes, the X-valley longitudinal and transverse effective masses
can be parameterized as $m_\Delta = 1.26\, m_0$ and $m_\perp =
0.244\, m_0$ across the entire series (excepting gapless CeN).

\begin{figure}[b]
\includegraphics[height=3.8cm]{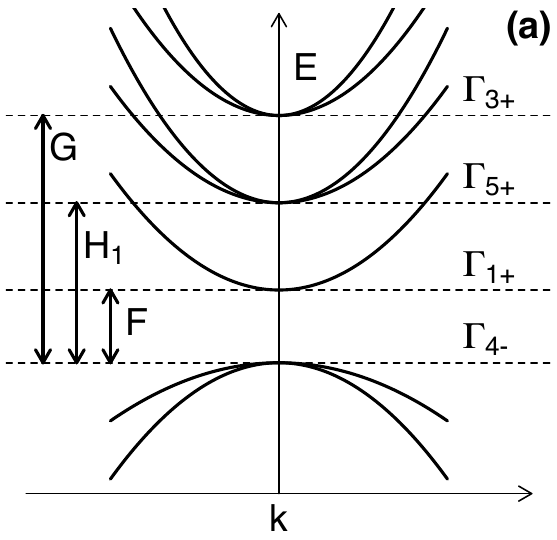}\hfill
\includegraphics[height=3.8cm]{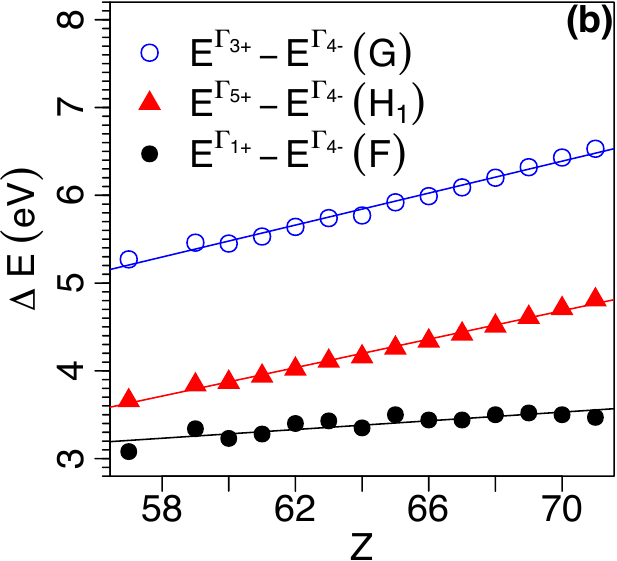}\hfill
\caption{\label{fig:Lawaetz}%
Band couplings determining Luttinger parameters. (a) shows a schematic \LnN{} band
structure at $\Gamma$ and labels couplings between conduction-band edges and the
valence-band top. (b) plots how energy gaps between bands associated with band
couplings vary across the \LnN{} series.\cite{misc-excl} Values are extracted from DFT
calculations ($4f$ electrons in the core, no spin-orbit coupling). Lines represent linear
fits to the corresponding data points.}
\end{figure}

\begin{figure*}[t]
\includegraphics[width=0.28\linewidth]{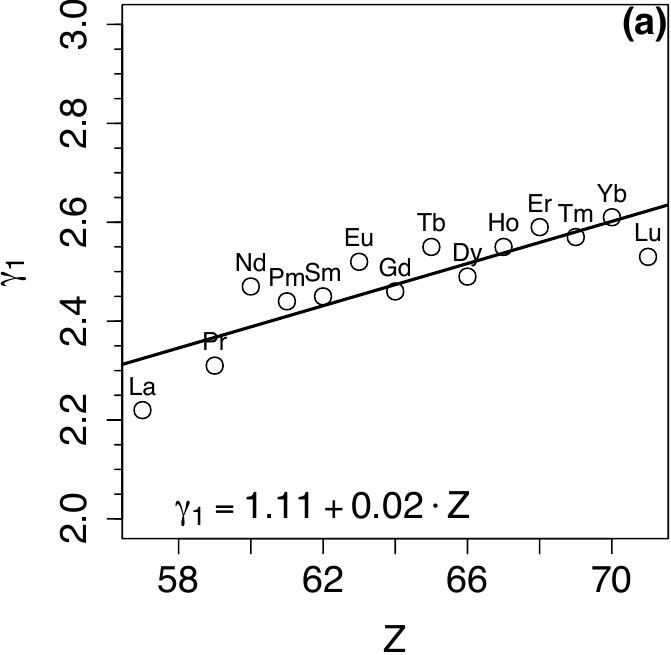}\hfill
\includegraphics[width=0.28\linewidth]{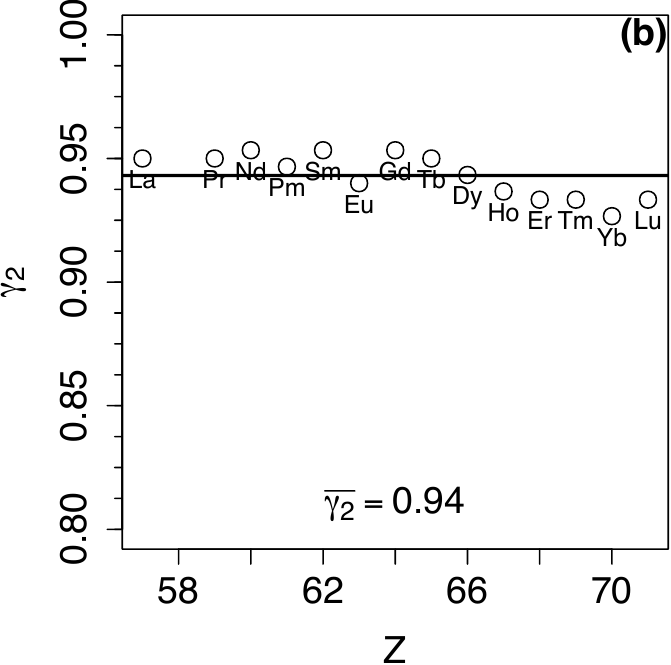}\hfill
\includegraphics[width=0.28\linewidth]{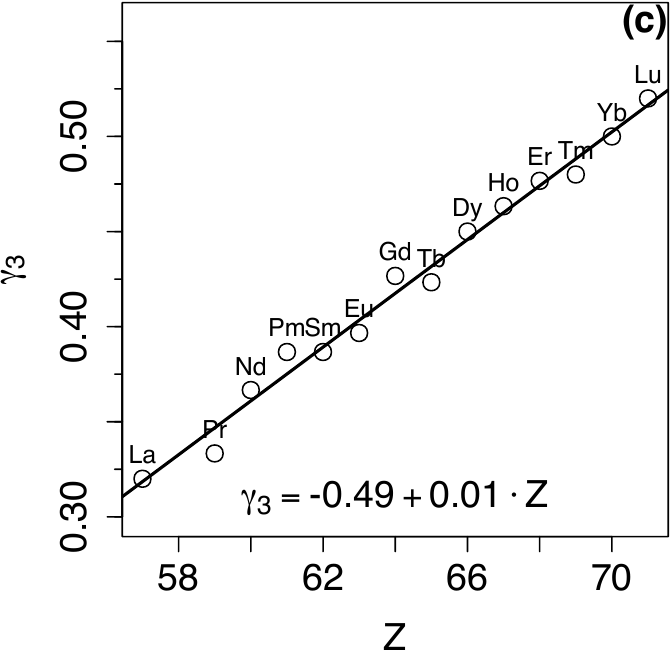}\hfill
\includegraphics[width=0.1165\linewidth]{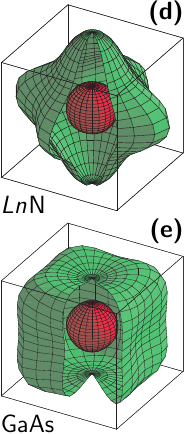} 
\caption{\label{fig:Luttinger}%
(a)-(c): Values for the Luttinger parameters entering the Shockley Hamiltonian
$\mathcal{H}_\mathrm{S}^{\Gamma}$ [Eq.~(\ref{eq:H_S})] across the \LnN{}
series.\cite{misc-excl} Results were obtained by fitting DFT valence-band
dispersions ($4f$ electrons in the core, no spin-orbit coupling). Lines and formulas
in (a) and (c) [(b)] represent linear fits to [the average of] the corresponding data points.
(d) Constant-energy surfaces for HH and LH bands in the \LnN{}s demonstrate the
valence band's octahedral anisotropy. The equivalent constant-energy surfaces of
conventional semiconductors like GaAs show cubic anisotropy (e). } 
\end{figure*}

\begin{figure*}[t]
\includegraphics[width=0.24\linewidth]{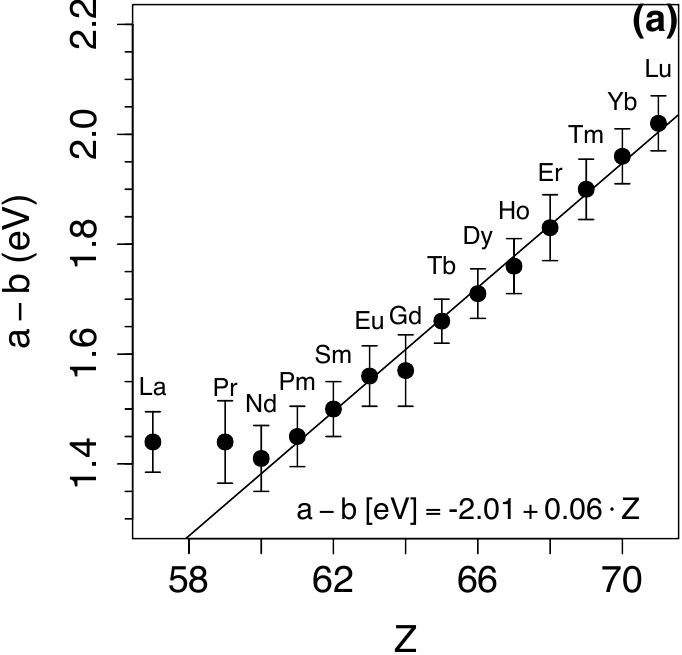}\hfill
\includegraphics[width=0.24\linewidth]{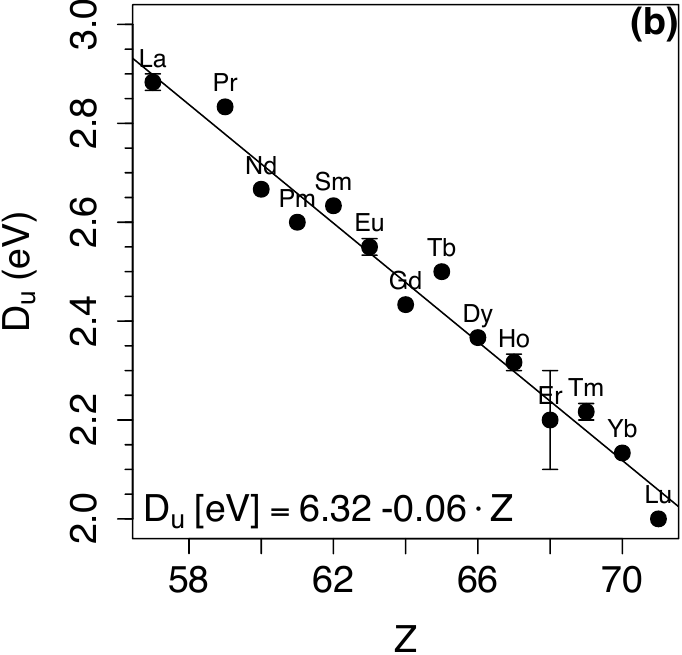}\hfill
\includegraphics[width=0.24\linewidth]{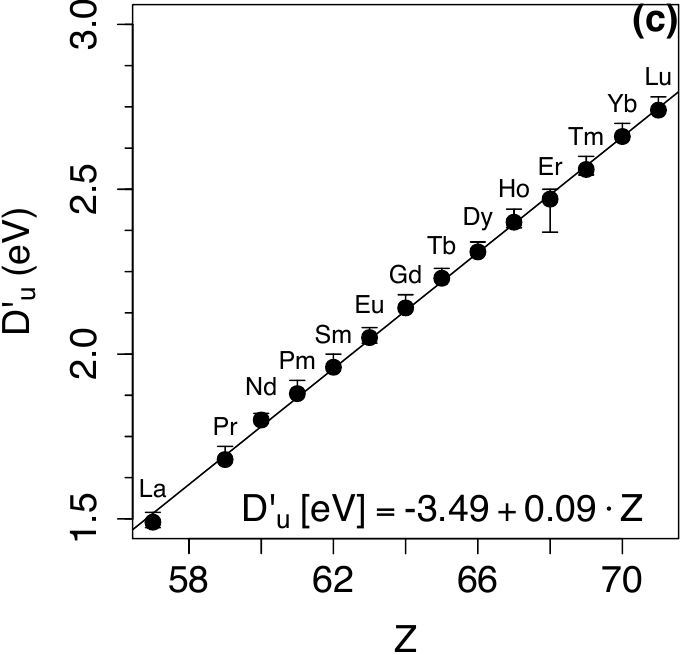}\hfill
\includegraphics[width=0.243\linewidth]{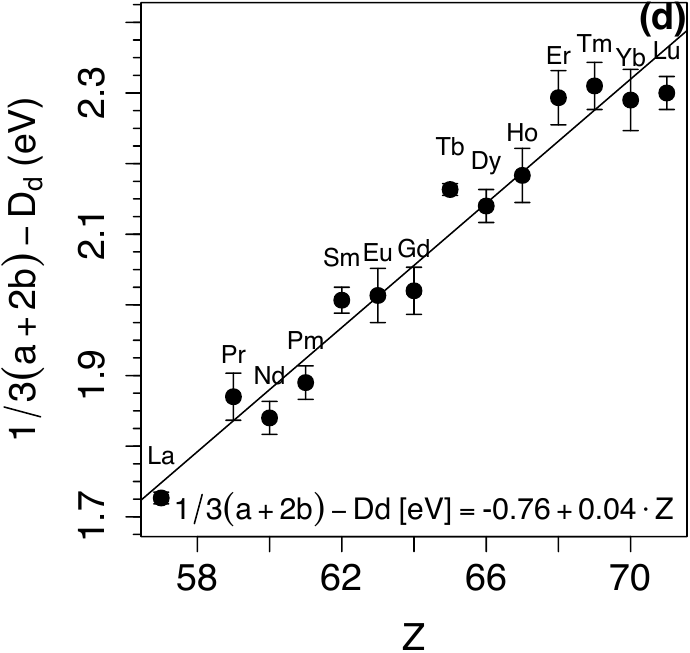}
\caption{\label{fig:defPot}%
Deformation potentials for the \textit{Ln}N series\cite{misc-excl} appearing in
the Bir-Pikus Hamiltonians $\mathcal{H}^{\mathrm{X}_j}_\mathrm{BP}$
[Eq.~(\ref{eq:X_BP})] and $\mathcal{H}^\Gamma_\mathrm{BP}$ [Eq.~(\ref{eq:H_BP})]
for the conduction and valence bands, respectively. Parameter combinations shown
in the plots are extracted from band-edge energy splittings obtained by DFT
calculations ($4f$ electrons in the core, no spin-orbit coupling) under
volume-preserving uniaxial strain in [001] direction (for $a-b$ and $D_u$), uniaxial
strain in [110] direction (for $D_u^\prime$), and isotropic strain [for
$\tfrac13(a+2b)-D_d$]. Plotted values are the average of deformation potentials
extracted for the same magnitude but opposite sign of the applied strain, with error
bars representing the associated variance. Lines and formulas represent linear fits to
the corresponding data points.}
\end{figure*}

\subsection{Valence-band Luttinger parameters}

The Luttinger parameters $\gamma_1$, $\gamma_2$ and $\gamma_3$ are the material-specific prefactors characterizing
the Shockley Hamiltonian $\mathcal{H}_\mathrm{S}^{\Gamma}$ [Eq.~(\ref{eq:H_S})].
Physically, $\gamma_1$ is a basic effective-mass parameter, while $\gamma_2$ and
$\gamma_3$ characterize the HH-LH energy splitting in the $\Delta$ and $\Lambda$
directions, respectively.\cite{Trebin1979, Winkler2003} The ratio $(\gamma_3-
\gamma_2)/\gamma_1$ is a measure for the band-warping anisotropy of the
valence-band dispersions.\cite{Lipari1970} We observe that the model reproduces very
well the \LnN{} valence-band structure near $\Gamma$ obtained using scalar-relativistic
DFT with $4f$ electrons in the core. See Fig.~\ref{fig:GdN_S_BP}(a) for a typical example.

Within conventional $\kk\cdot\vek{p}$ theory,\cite{Lawaetz1971,
Yu2010} the Luttinger parameters are related to momentum matrix
elements between the valence-band top and the nearby conduction-band
edges at $\Gamma$.\cite{Lawaetz1971} Figure~\ref{fig:Lawaetz}(a)
illustrates the relevant band couplings for the \LnN{}s using the
notation of Ref.~\onlinecite{Lawaetz1971}. More explicitly, the
relations between individual band couplings and Luttinger parameters
read
\begin{subequations}\label{eq:Interband}
\begin{align}
\gamma_1 &= -\frac{1}{3}\,(F + 2G + 2H_1 + 2H_2)-1 \,\, ,\\
\gamma_2 &= -\frac{1}{6}\,(F + 2G - H_1 - H_2) \,\, ,\\
\gamma_3 &= -\frac{1}{6}\,(F - G + H_1 - H_2) \,\, .
\end{align}
\end{subequations}
As $H_2$ pertains to the coupling to the remote $\Gamma_{4+}$
conduction band, this band-coupling contribution has been omitted
from Fig.~\ref{fig:Lawaetz}(a), and we assume $H_2=0$.
Interestingly, the parity of conduction- and valence-band states at
$\Gamma$ is opposite to the pattern realized in conventional
semiconductors.\cite{Yu2010, Winkler2003}

Striking trends for the Luttinger parameters across the \LnN{} series are
apparent from Figs.~\ref{fig:Luttinger}(a)-(c): $\gamma_1$ increases slightly with atomic
number $Z$, $\gamma_2$ is basically constant, and $\gamma_3$ rises linearly over a
substantial range but remains systematically smaller than $\gamma_2$. These patterns
are very different from those exhibited by conventional
semiconductors.\cite{Vurgaftman2001, Vurgaftman2003} The strong band warping quantified
by $(\gamma_3 - \gamma_2) / \gamma_1$ is of particular note. In typical zincblende
semiconductors, this ratio is of the order of $0.05\dots 0.1$ (Ref.~\onlinecite{Winkler2003}),
whereas in \LnN{}s it is of the order of $-0.2$. As a consequence of the negative sign, the
\LnN{} valence-band anisotropy is octahedral and not cubic as in conventional semiconductors.
This difference is illustrated by the shape of constant-energy surfaces for HH and LH bands
in \LnN{}s [Fig.~\ref{fig:Luttinger}(d)] and zincblende semiconductors [Fig.~\ref{fig:Luttinger}(e)].

Inverting Eq.~(\ref{eq:Interband}) under the assumption $H_2=0$
provides values for the coefficients $F$, $G$, and
$H_1$ across the series. Simple considerations based on their
microscopic definition\cite{Lawaetz1971} lead to the expectation
that these scale with the inverse of the energy gap between coupled
bands and also with the inverse of the squared lattice constant. The
monotonic increase of the gap with increasing atomic number $Z$ [see
Fig.~\ref{fig:Lawaetz}(b)] then competes with the concomitant
decrease of the lattice constant.  We observe the variation of the
coefficient $G$ across the series to be largely gap-determined,
while that of $F$ and $H_1$ is in line with the variation of the
lattice constant. However, as already noted in
Ref.~\onlinecite{Lawaetz1971} for conventional semiconductors, a
quantitatively accurate discussion of the coefficients $F$, $G$,
$H_1$ and, thus, of the Luttinger parameters requires a more refined
analysis.

\subsection{Deformation potentials --- Strain}

The application of mechanical strain in the linear regime results in energy
shifts and splittings of the conduction- and valence-band edges. This is captured
by the Bir-Pikus Hamiltonians $\mathcal{H}^{\mathrm{X}_j}_\mathrm{BP}$
[Eq.~(\ref{eq:X_BP})] and $\mathcal{H}^\Gamma_\mathrm{BP}$ [Eq.~(\ref{eq:H_BP})].
Thus strain can be exploited as a method for engineering quantum wells and developing
advanced optoelectronic and electronic device architectures.\cite{IvchenkoBook}
Also, from an experimental perspective, strain is often unavoidable in thin films due to
lattice mismatch between the substrate and epilayer, and across successive
\LnN{} layers, which directly influences band curvature, degeneracy, and band offsets
in heterostructures. Here we show how the Bir-Pikus Hamiltonians provide a
versatile description of how bulk-\LnN{} materials respond to strain and examine
series-wide trends for the deformation potentials.

Considering band-edge differences for a given strain configuration as a function
of strain enables extraction of certain combinations of deformation
potentials. For example, volume-preserving uniaxial strain in [001] direction
characterized by a diagonal strain tensor with $\epsilon_{xx}=\epsilon_{yy}=
-\tfrac12\epsilon_{zz}$ induces a HH-LH splitting at
$\Gamma$ of magnitude $D_u\epsilon_{zz}$.  This is illustrated in Fig.~\ref{fig:GdN_S_BP}(b).
For the same type of strain, the conduction-band edge at X$_z$ is shifted by
an amount $(a-b)\epsilon_{zz}$, while the shift in the degenerate X$_x$ and
X$_y$ valleys is $-\tfrac12(a-b)\epsilon_{zz}$ (Fig.~\ref{fig:GdN_CBM}). See
methods described in Sec.~\ref{sec:meth-strain} below for more details, e.g.,
on our procedure for extracting $a-b$. As is well-known,\cite{Ranvaud1979}
deformation potentials for the conduction and valence bands relevant for isotropic
strain (diagonal strain tensor with $\epsilon_{xx} = \epsilon_{yy} = \epsilon_{zz}$)
cannot be determined separately; only their combination $\tfrac13(a+2b)-D_d$
is accessible.

Given the deformation potentials derived from band-edge splittings and the
independently fitted Luttinger parameters, the accuracy of our
effective-Hamiltonian description can be tested by comparing DFT
valence-band dispersions near $\Gamma$ in the presence of strain to the
dispersions resulting from diagonalizing the effective Hamiltonian
$\mathcal{H}^\Gamma_\mathrm{S}+\mathcal{H}^\Gamma_\mathrm{BP}$. We find
excellent agreement as illustrated, e.g., in Figs.~\ref{fig:GdN_S_BP}(b) and \ref{fig:GdN_S_BP}(c).

The accurately determined valence-band deformation potentials $D_u$
and $D_u^\prime$ show an almost perfect linear variation as a
function of the \textit{Ln} atomic number $Z$, with $D_u$
systematically decreasing and $D_u^\prime$ increasing. See
Figs.~\ref{fig:defPot}(b) and \ref{fig:defPot}(c). They both have
positive signs, as is the case for conventional semiconductors, and
their magnitudes are slightly smaller than in zinc-blende
materials.\cite{Winkler2003} Except for the two lightest members of
the \textit{Ln} series, $a-b$ also varies linearly with $Z$
[Fig.~\ref{fig:defPot}(a)]. The positive sign implies that
compressive uniaxial strain ($\epsilon_{zz} < 0$) leads to an
accumulation of conduction-band charge carriers in the valley X$_z$
aligned along the strain axis (see Fig.~\ref{fig:GdN_CBM}), i.e.,
the same behavior as exhibited by AlAs.\cite{Shayegan2006} The
combination $\tfrac13(a+2b)-D_d$ shown in Fig.~\ref{fig:defPot}(d)
also turns out to have a positive sign for the \LnN{}s.  Therefore,
the indirect band gap reduces under hydrostatic compression, unlike
the direct band gap at $\Gamma$ in conventional
semiconductors.\cite{Ranvaud1979, Winkler2003}

\begin{figure}[t]
\includegraphics[height=4.05cm]{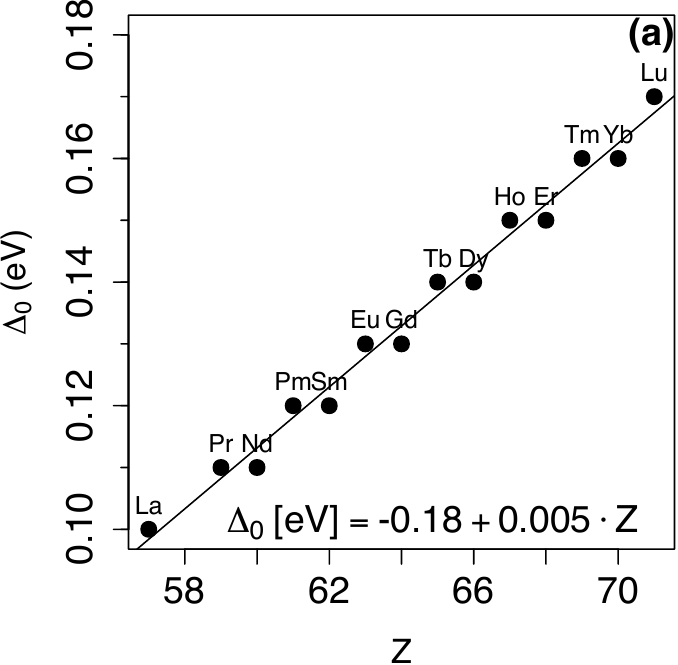}\hfill
\includegraphics[height=4cm]{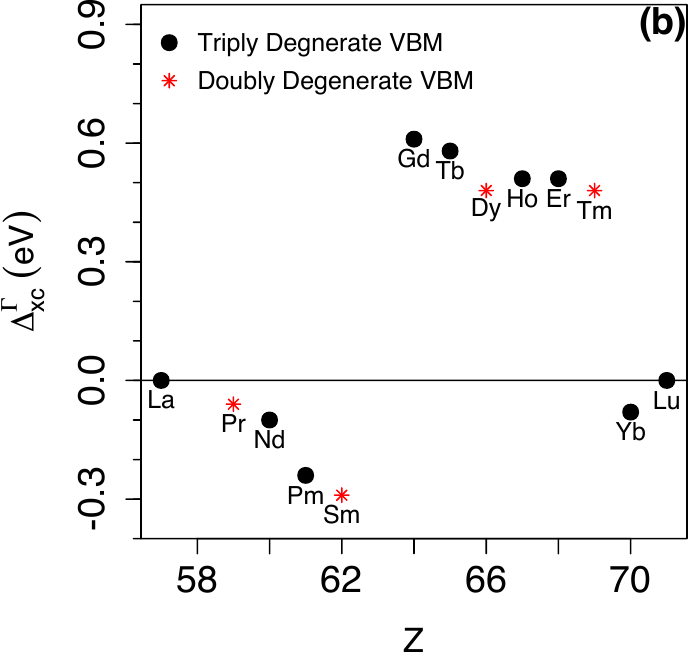}
\caption{\label{fig:SO_Ex}%
(a)~Spin-orbit gap $\Delta_0$ and (b)~exchange splitting $\Delta_\mathrm{xc}^\Gamma$
for the \LnN{} valence band at $\Gamma$.\cite{misc-excl} Values are extracted from fully
relativistic DFT calculations with $4f$ electrons in the core (for $\Delta_0$) and
scalar-relativistic DFT calculations with $4f$ electrons in valence (for
$\Delta_\mathrm{xc}^\Gamma$). Data points indicated by a red star in (b) mark cases
where an exchange-induced Jahn-Teller-like distortion reduces crystal symmetry and the
three-fold degeneracy of spin-resolved valence-band maxima is lifted.}
\end{figure}

\begin{figure*}[t]
\includegraphics[width=0.325\linewidth]{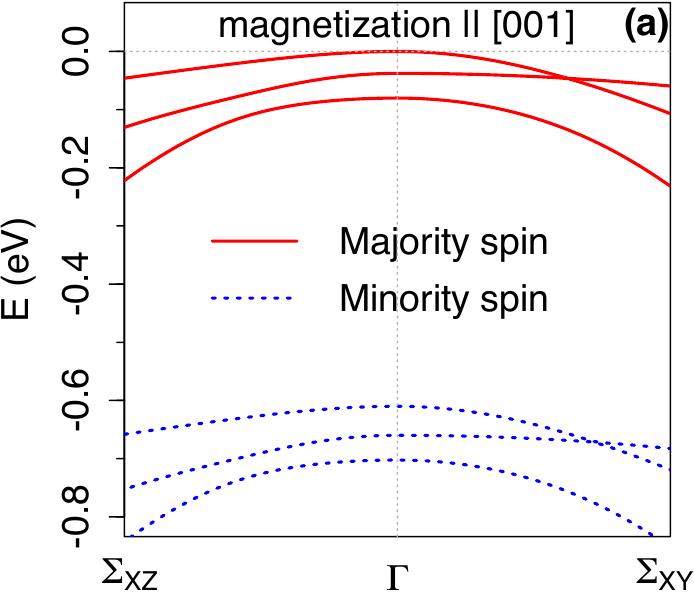}\hfill
\includegraphics[width=0.325\linewidth]{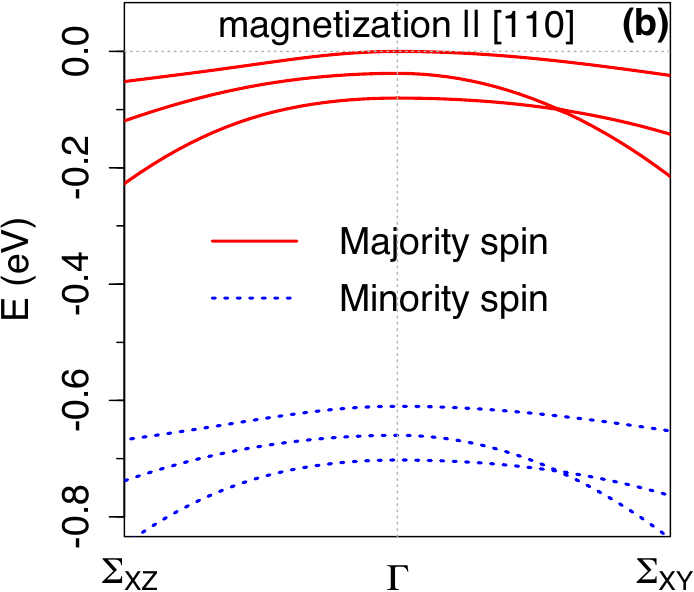}\hfill
\includegraphics[width=0.325\linewidth]{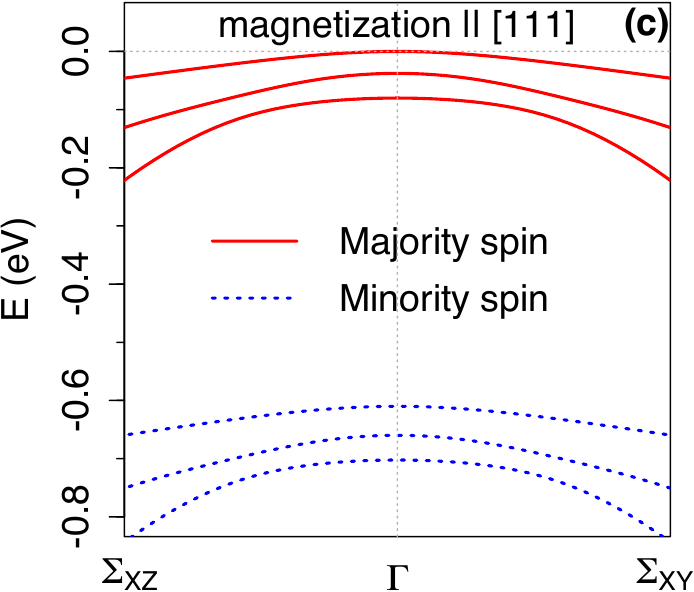} 
\caption{\label{fig:magDirect}%
Easy-axis-dependent structure in \LnN{} valence-band splittings. Plots were created
using GdN parameters in the valence-band Hamiltonian (\ref{eq:H_K}) without strain
($\epsilon=0$) and assuming different magnetization directions: (a)~$\vek{\hat{m}}
\parallel\vek{\hat{z}}\equiv [001]$, (b)~$\vek{\hat{m}}\parallel [110]$, and
(c)~$\vek{\hat{m}}\parallel[111]$.}
\end{figure*}

\subsection{Valence-band spin-orbit and exchange splittings}

The spin-orbit gap $\Delta_0$ is expected to follow trends of atomic spin-orbit
splittings.\cite{Braunstein1962, Winkler2003} The approximately linear increase
of $\Delta_0$ with the $Ln$ atomic number $Z$ bears out this expectation
[Fig.~\ref{fig:SO_Ex}(a)]. The magnitude of $\Delta_0$ is comparable
to that found in conventional (zinc-blende) semiconductors with light anions,
such as GaN, GaP, InN, InP, CdS, and HgS.\cite{Winkler2003} A sophisticated
theoretical understanding of $\Delta_0$ in these materials has been developed
over time,\cite{Braunstein1962, Cardona1988, Winkler2003}, which could be usefully
adapted to treat spin-orbit effects in the \LnN{}s more carefully than seemed to
be historically warranted.\cite{Larson2007, Mitra2008, Cheiwchanchamnangij2015}

Intriguing trends emerging across the \LnN{}s for the exchange splitting's magnitude
and sign at $\Gamma$ are illustrated in Fig.~\ref{fig:SO_Ex}(b).
These have been the subject of earlier theoretical
investigation,\cite{Cheiwchanchamnangij2015} but results presented here differ
somewhat from previous ones due to the slightly different treatment of the $4f$
electrons (see methods described in Sec.~\ref{sec:meth-DFT} for details). For the
first half of the series, $\Delta_\mathrm{xc}$ is negative, and its magnitude
increases approximately linearly as a function of the \textit{Ln} atomic number $Z$.
For GdN through to TmN, the sign of $\Delta_\mathrm{xc}$ is switched to positive and
stays approximately constant. Then YbN switches back to negative $\Delta_\mathrm{xc}$,
with magnitude comparable to that of PrN and NdN. For reference, all \LnN{} band
structures calculated for this work using DFT with $4f$ electrons in valence
are available in the Supplementary Material.

In certain cases, proper accounting of exchange interaction among $4f$ electrons
(Hund's rules) requires a Jahn-Teller-like distortion that reduces the crystal symmetry
to tetragonal. These are marked by a red star in Fig.~\ref{fig:SO_Ex}(b). The reduced
symmetry results in the splitting of threefold degeneracy at the valence-band edge,
and the given value of $\Delta_\mathrm{xc}$ corresponds to the energy difference
between the doubly-degenerate majority and minority valence-band maxima. 

An important physical insight emerges when the effective-Hamiltonian description is applied
to the situation with spin-orbit coupling and exchange splitting both finite, which
is challenging to treat within DFT. Considering the respective magnitudes of $\Delta_0$
and $\Delta_\mathrm{xc}^\Gamma$ across the \LnN{} series (see Fig.~\ref{fig:SO_Ex} and
Table~\ref{table:VB} in the Suppelmentary Material), it emerges that the first half of
the series and YbN have $\Delta_0\gtrsim\Delta_\mathrm{xc}^\Gamma$. Thus, spin-orbit
effects are important or even dominant in these materials. This is reflected in the
valence-band structure by having clear remnants of the spin-$\tfrac32$ quadruplet and
spin-$\tfrac12$ doublet characterizing the nonmagnetic phase
($\Delta_\mathrm{xc}^\Gamma=0$).  See Fig.~\ref{fig:XCvsSO}(b). In contrast, for GdN
to TmN, $\Delta_0\ll\Delta_\mathrm{xc}^\Gamma$, and the dominant exchange
splitting restores the clear distinction between three clustered bands for both the
majority and minority spin states, as seen in Fig.~\ref{fig:XCvsSO}(c). Spin-orbit-related
splittings are then a small correction, as observed in previous DFT studies,\cite{Larson2007,
 Mitra2008, Cheiwchanchamnangij2015} but this is not fundamentally due to the spin-orbit
 coupling by itself being negligible.

Interestingly, the distinctive structure in the majority- and minority-spin valence-band
dispersions in materials where spin-orbit splitting is quenched provides a fingerprint
for the magnetization direction $\vek{\hat{m}}$. This is demonstrated in Fig.~\ref{fig:magDirect}.
Distinctive patterns of band (anti-)crossings are associated with different directions $\vek{\hat{m}}$,
making it possible to use precision spectroscopy to infer details of the \LnN{} magnetic state.

The richness of the valence-band structure contrasts with the relative simplicity of the
conduction band. As expected from symmetry, the $X_{4+}$ conduction-band edge is merely shifted
by the influence of spin-orbit coupling [see Fig.~\ref{fig:GdN_IR}(b)]. The magnitude
of the exchange splitting emerging below the Curie temperature will be partly affected by
spin-orbit effects, but there is no lifting of degeneracies or intricate fine structure like in
the valence band.

\section{Conclusion}
\label{sec:concl}

We have performed a comprehensive study of lanthanide-nitride band-structure
properties, linking these to symmetry-constrained effective Hamiltonians\cite{Bir1974}
for the conduction band at the X point and the valence band at the $\Gamma$ point.
The effective Hamiltonians faithfully reproduce the DFT band dispersions near
the high-symmetry points, making them useful tools for describing heterostructures
and designing electronic devices. In particular, the response to strain (introduced
naturally or by design) is accurately captured within these models.

Two key parameters relevant for spintronic applications of the lanthanide-nitride
materials are the valence-band spin-orbit gap and the exchange splitting. Both
quantities have been extracted from carefully performed DFT calculations, and the
effective valence-band Hamiltonian makes it possible to systematically explore their
interplay. Spin-orbit coupling is quenched by the large magnitude of the exchange
splitting in most species from the upper half of the series. Although these
materials are in the exchange-dominated regime, spin-orbit coupling still gives
rise to features in the spin-resolved valence-band structure that contain
a fingerprint of the magnetization direction, thus rendering the latter accessible
to spectroscopic detection. The lighter members of the series and YbN are in the
spin-orbit-dominated regime where the top of the valence band is an exchange-split
spin-$\tfrac32$ quadruplet.

\begin{table*}
\caption{\label{tab:DFTparams}%
Basic parameters used in Quantum-Espresso\cite{Giannozzi2009, Giannozzi2017} DFT calculations
with the three pseudopotential options employed in this work. $S^{(Ln)}$ denotes the \textit{Ln}
atomic spin (associated with $2S^{(Ln)}$ unpaired $f$ electrons), and $\mu_\mathrm{B}$ is the
Bohr magneton.}
\begin{ruledtabular}
\begin{tabular}{llll}
category & scalar-relativistic (PSLibaray) & fully-relativistic (PSLibaray) & scalar-relativistic (Topsakal) \\
\colrule
$4f$-electron treatment & in core & in core & in valence \\
Hubbard $U$ & $U_d = 4.65\,$eV & $U_d = 4.65\,$eV & $U_d = 5.10\,$eV;\;
$U_f = 6.20\,$eV \\
plane-wave cutoffs & $E_{\mathrm{cut}}^{\psi}=45\,$Ry;\; $E_{\mathrm{cut}}^{\rho}=
360\,$Ry & $E_{\mathrm{cut}}^{\psi}=50\,$Ry;\; $E_{\mathrm{cut}}^{\rho}=400\,$Ry &
$E_{\mathrm{cut}}^{\psi}=100\,$Ry;\; $E_{\mathrm{cut}}^{\rho}=400\,$Ry \\
Gaussian smearing & $0.02\,$Ry & $0.02\,$Ry & $0.0004\,$Ry \\
spin treatment & spin-degenerate (1-spin) & non-collinear with SOC (4-spin) & spin-polarized (2-spin) \\
starting magnetization & --- & --- & \textit{Ln}: $2S^{(Ln)}\,\mu_\mathrm{B}$;\;
N: $-0.1\,\mu_\mathrm{B}$
\end{tabular}
\end{ruledtabular}
\end{table*}

\begin{table*}
\caption{\label{tab:latticeConst}%
Lattice constants used in the DFT calculations. These are experimental values
listed in Table~II of Ref.~\onlinecite{Larson2007} and also reported in
Refs.~\onlinecite{Natali2013} (LaN), \onlinecite{svane1998electronic} (CeN),
\onlinecite{natali2010epitaxial} (GdN), \onlinecite{horne2004electronic} (EuN),
\onlinecite{suehiro2004preparation} (LuN) and \onlinecite{Hulliger1979} (all
other \LnN{}s except PmN). For PmN, the lattice constant has not been measured,
so we instead used the average of the values for NdN and SmN.}
\begin{ruledtabular}
\begin{tabular}{cccccccccccccccc}
\LnN{} & LaN & CeN & PrN & NdN & PmN & SmN & EuN & GdN & TbN & DyN & HoN & ErN & TmN
& YbN & LuN \\
$a$ (\AA) & $5.30$  & $4.87$  & $5.17$  & $5.15$ & $5.10$ & $5.04$ & $5.00$ & $4.98$ & $4.92$ & $4.90$ & $4.87$ & $4.83$ & $4.80$ & $4.78$ & $4.76$ \\
\end{tabular}
\end{ruledtabular}
\end{table*}

Clear trends are observed for the variation of band parameters across the series.
While a preliminary understanding of some of these trends has been developed in
the present work, more detailed analysis is needed to gain deeper insight into
the relevant physical mechanisms. Juxtaposition of the well-understood behavior
of conventional (e.g., zinc-blende) semiconductor materials provides useful
intuition and a sophisticated theoretical foundation on which future investigations
of the lanthanide-nitride band structure can build. Such studies may reveal
further qualitative differences between the \LnN{} series and more familiar zinc-blende materials,
like we found for the valence-band anisotropy (octahedral in the \LnN{}s rather than
cubic as in zinc blende) and for the parity of conduction- and valence-band states at
the $\Gamma$ point.

The comprehensive set of band parameters provided as part of this work will
hopefully stimulate broader interest in, and facilitate easier access to,
lanthanide-nitride materials properties. Interpolation could be used to derive
values applicable to \LnN{} alloys that are increasingly attracting attention
because they offer exquisite control of the exchange splitting.\cite{Rivera2026}
Utilizing powerful modeling capabilities should enable these materials to reach
their full potential as key ingredients in novel technological applications.
Most immediately, we can envision using the band-structure models as a
foundation for theoretical descriptions of \LnN{} heterostructures, to calibrate
tuning of the conduction-band valley polarization via epitaxial substrate strain,
and to maximize the tunnel magnetoresistance in cryogenic memory applications.

\section{Methods}
\label{sec:methods}

\subsection{Density-Functional Theory}
\label{sec:meth-DFT}

To address known DFT issues with strongly correlated, localized $4f$ electrons
resulting in inaccurate ground states and symmetry-breaking artifacts, we use a
dual-pseudopotential strategy. Pseudopotentials with the $4f$ electrons treated as core
electrons~\cite{DalCorso2014} (scalar and fully relativistic) were used to capture the
general form of the paramagnetic band dispersions.  Then, pseudopotentials with $4f$
electrons in valence~\cite{Topsakal2014} were used to capture the exchange
splitting of the valence-band edge. All DFT calculations were performed using the Quantum
ESPRESSO software suite.\cite{Giannozzi2009, Giannozzi2017} Exchange-correlation
was treated within the Generalized Gradient Approximation (GGA) using the
Perdew-Burke-Ernzerhof (PBE) functional.  

Hubbard-$U$ corrections are required for the \textit{Ln} $5d$ and $4f$ states in order to
open a bandgap and to correctly place the $4f$ levels relative to the conduction-band minimum.
Due to the interdependence of the Hubbard-$U$ parameters, and to enable comparison across the
\LnN{} series, we employed the same procedure as Larson and Lambrecht~\cite{Larson2007}
of keeping $U_d$ constant across the series and scaling $U_f$ linearly across the series,
after tuning both to the experimental values of GdN. The $U_d$ parameter was calibrated
to reproduce the experimentally established paramagnetic direct bandgap of $1.31\,$eV at
the X point in GdN.\cite{Trodahl2007} This procedure yields $U_d = 4.65\,$eV for the
fully relativistic $4f$-in-core calculations including spin-orbit coupling and
$U_d = 5.10\,$eV for the $4f$-in-valence calculations (where the spin-averaged band gap
is constrained to the same value). Additionally, $U_f$ values for $4f$-in-valence
calculations were tuned to reproduce the experimentally inferred separation between the
majority-spin $4f$ states and the conduction-band minimum in GdN
($7.8\,$eV),\cite{Kneisel2025} and scaled across the series according to Hartree-Fock values for $U_f$.\cite{Larson2007, mannAtomicStructureCalculations1968}
To ensure the $4f^n$ electron configuration converged to by Quantum ESPRESSO was the true ground state,
we manually controlled the Hubbard occupation matrix to start with that of the lowest-energy,
zero-momentum eigenstate of a model Hamiltonian describing the $4f^n$-electron shell in a cubic crystal
field. The model Hamiltonian was defined and diagonalised using Quanty.\cite{Quanty2026,Haverkort2012} Full
details are available in Ref.~\onlinecite{Trewick2026}.

A summary of the fundamental computational parameters across the differing pseudopotential
schemes is provided in Table~\ref{tab:DFTparams}. All calculations were performed using
lattice constants fixed to established experimental values (collected in
Table~\ref{tab:latticeConst}) to ensure consistency across the different pseudopotential
approaches. For the general band structure following the standard FCC $k$-path, we used a
100 $k$-point mesh, which was increased to a 300 $k$-point mesh for parameter extraction. 

All band structures calculated for CeN turned out to be half-metallic. We therefore
exclude this material from our analysis, as it systematically falls out of the
general trends exhibited consistently by all other \LnN{}s.

\subsection{Conduction band effective masses}
\label{sec:meth-CBmass}

We extract the effective masses for the $\Delta$, V and S\cite{misc-ZS} directions in the Brillouin
zone using parabolic fits to DFT band dispersions. The fitting range is optimized for
yielding minimal variation of the extracted mass value. This method turns out to be more
reliable than numerically calculating the second derivative of the band dispersion. Values for
$m_\Delta$ obtained this way are very accurate, but systematic numerical errors manifest in a slight
difference between the obtained effective masses $m_\mathrm{V}$ and $m_\mathrm{S}$. We
define $m_\perp = \tfrac12(m_\mathrm{V}+m_\mathrm{S})$ and use $|m_\mathrm{V}-
m_\mathrm{S}|$ for the error bars in Fig.~\ref{fig:CB_mass}(b).

\subsection{Luttinger parameters}
\label{sec:meth-Luttinger}

Diagonalization of the Shockley Hamiltonian $\mathcal{H}_\mathrm{S}^{\Gamma}
(\kk)$ [Eq.~(\ref{eq:H_S})] yields distinctive dispersions for different
directions of $\kk$. For example, one finds for the $\Delta$ direction
($\kk \parallel \braket{001}$)
\begin{subequations}\label{eqs:DeltaDisp}
\begin{align}
E_\mathrm{HH}(k_\Delta) &= -\tfrac{\hbar^2}{2 m_0}\left( \gamma_1 - 2\gamma_2
\right) k_\Delta^2 \,\, ,\\
E_\mathrm{LH}(k_\Delta) &= -\tfrac{\hbar^2}{2 m_0}\left( \gamma_1 + 4\gamma_2
\right) k_\Delta^2 \,\, .
\end{align}
\end{subequations}
The dispersions in $\Lambda$ direction
($\kk \parallel \braket{111}$) are
\begin{subequations}\label{eqs:LambdaDisp}
\begin{align}
E_\mathrm{HH}(k_\Lambda) &= -\tfrac{\hbar^2}{2 m_0}\left( \gamma_1 - 2\gamma_3\right) k_\Lambda^2 \,\, ,\\
E_\mathrm{LH}(k_\Lambda) &= -\tfrac{\hbar^2}{2 m_0}\left( \gamma_1 + 4\gamma_3\right) k_\Lambda^2 \,\, .
\end{align}
\end{subequations}
Finally, in the $\Sigma$ direction
($\kk \parallel \braket{110}$), the degeneracy between HH bands is
further lifted so that there are three dispersions
\begin{subequations}\label{eqs:SigmaDisp}
\begin{align}
E_\mathrm{HH}(k_\Sigma) &= -\tfrac{\hbar^2}{2 m_0}\left( \gamma_1 - 2 \gamma_2\right)
 k_\Sigma^2 \,\, ,\\
E_\mathrm{HH'}(k_\Sigma) &= -\tfrac{\hbar^2}{2 m_0}\left( \gamma_1 + \gamma_2 - 3 \gamma_3\right) k_\Sigma^2 \,\, ,\\
E_\mathrm{LH}(k_\Sigma) &= -\tfrac{\hbar^2}{2 m_0}\left( \gamma_1 + \gamma_2 + 3 \gamma_3\right) k_\Sigma^2 \,\, .
\end{align}
\end{subequations}

We obtain values for $\gamma_1$ and $\gamma_2$ by fitting the DFT band
dispersions in $\Delta$ direction to the Shockley-Hamiltonian spectrum in
Eqs.~(\ref{eqs:DeltaDisp}). Similarly, fitting the dispersions in  $\Lambda$ direction
to Eqs.~(\ref{eqs:LambdaDisp}) yields $\gamma_3$ and a cross-check for $\gamma_1$.
The accuracy of the model can be evaluated by comparing DFT and the
model prediction [Eqs.~(\ref{eqs:SigmaDisp})] for dispersions in the $\Sigma$
direction, using the full set of previously obtained Luttinger parameters.

\subsection{Strain}
\label{sec:meth-strain}

In the DFT calculations, strain was applied to the crystal structure by deforming the
primitive lattice vectors according to $\vek{R}^\prime = (\openone_{3\times 3} + \epsilon) \cdot \vek{R}$,
where $\vek{R}$ is the unstrained lattice vector, $\vek{R}^\prime$ is the deformed lattice vector, and
$\epsilon$ is the rank-2 strain tensor.~\cite{Nielsen1985} As strain changes both
the lengths and the angles of the lattice vectors, atomic positions were given in crystal
(fractional) coordinates, ensuring that each atom moves consistently with the deformed
lattice, maintaining its correct fractional position as the cell shape changes.
When implementing uniaxial strains, exact volume conservation was achieved by
mandating $\det (\openone_{3\times 3} + \epsilon)=1$. This is ensured by the relations
$\epsilon_{xx}=\epsilon_{yy}=(1+\epsilon_{zz})^{-1/2}-1$ for uniaxial strain in [001] direction and
$\epsilon_{zz}=\epsilon_{xy}^2 / (1-\epsilon_{xy}^2)$ for uniaxial strain in [110] direction.

The Bir-Pikus Hamiltonian\cite{Bir1974} constitutes an approximate treatment of small
strain that is accurate to first order in strain-tensor components. Hence, volume-preserving
uniaxial strain in [001] direction is described within this formalism via a diagonal strain tensor having
$\epsilon_{xx}=\epsilon_{yy}=-\frac{1}{2}\epsilon_{zz}$, which is the linear approximation
of the exact relation given above. It satisfies $\trace  (\epsilon)=0$ and, according to the
Hamiltonians $\mathcal{H}^{\mathrm{X}_j}_\mathrm{BP}$ [Eq.~(\ref{eq:X_BP})] and
$\mathcal{H}^\Gamma_\mathrm{BP}$ [Eq.~(\ref{eq:H_BP})], shifts the conduction-band
edge $E_{\mathrm{X}_z}$, HH band edge $E_\mathrm{HH}$ and LH band edge $E_\mathrm{LH}$ such that the following relations hold:
\begin{subequations}
\begin{align}\label{eq:unistrainEGX}
E_{\mathrm{X}_z}(\epsilon_{zz}) - \frac{2 E_\mathrm{HH}(\epsilon_{zz}) +
E_\mathrm{LH}(\epsilon_{zz})}{3} &= (a-b)\,\epsilon_{zz} + E_\mathrm{g}^{\Gamma
\text{-}\mathrm{X}}\,\, , \\
E_\mathrm{HH}(\epsilon_{zz}) - E_\mathrm{LH}(\epsilon_{zz}) &= 3 D_u \,
\epsilon_{zz} \,\, .
\end{align}
\end{subequations}
These relations form the basis for extracting the parameters $a-b$
and $D_u$ from DFT band-edge shifts due to uniaxial
strain in [001] direction.

For discussing uniaxial strain in [110] direction within the
Hamiltonians $\mathcal{H}^{\mathrm{X}_j}_\mathrm{BP}$
[Eq.~(\ref{eq:X_BP})] and $\mathcal{H}^\Gamma_\mathrm{BP}$
[Eq.~(\ref{eq:H_BP})], we consider the strain tensor with only
$\epsilon_{xy}=\epsilon_{yx}$ being nonzero. Such strain completely
eliminates degeneracies of the band edges [see
Fig.~\ref{fig:GdN_S_BP}(c)].  However, focusing just on the band-edge
shifts can only yield the magnitude of the deformation potential
$D_u^\prime$, but leaves the sign ambiguous. We therefore consider
band dispersions in $\Sigma_{xy}$ direction, where the degeneracy of
the HH bands is already lifted in the unstrained limit [see
Eqs.~(\ref{eqs:SigmaDisp})],
\begin{subequations}
\begin{align}
E_\mathrm{HH}(k_\Sigma, \epsilon_{xy}) &= -\tfrac{\hbar^2}{2 m_0}\, \left( \gamma_1
- 2 \gamma_2 \right)\, k_\Sigma^2\,\, , \\
E_\mathrm{HH'}(k_\Sigma, \epsilon_{xy}) &= -\tfrac{\hbar^2}{2 m_0}\, \left( \gamma_1
+\gamma_2 - 3 \gamma_3 \right)\, k_\Sigma^2 + 2 D_u^\prime\,\epsilon_{xy}
\,\, , \\
E_\mathrm{LH}(k_\Sigma, \epsilon_{xy}) &= -\tfrac{\hbar^2}{2 m_0}\, \left( \gamma_1
+ \gamma_2 + 3\gamma_3 \right)\, k_\Sigma^2 - 2 D_u^\prime\,\epsilon_{xy}
\,\, , 
\end{align}
\end{subequations}
allowing us to determine $D_u^\prime$ without any ambiguity.

Isotropic (hydrostatic) strain is described via a diagonal strain
tensor with $\epsilon_{xx} = \epsilon_{yy} = \epsilon_{zz}$.  By
definition, this type of strain is not volume-preserving.  The
associated band-edge shifts satisfy
\begin{subequations}
\begin{align}\label{eq:hydrostrainEGX}
E_{\mathrm{X}_z}(\epsilon_{zz}) - E_\mathrm{HH}(\epsilon_{zz}) &= \left[
\tfrac13(a + 2b) - D_d\right] \trace (\epsilon) + E_\mathrm{g}^{\Gamma
\text{-}\mathrm{X}}\,\, , \\
E_\mathrm{HH}(\epsilon_{zz}) - E_\mathrm{LH}(\epsilon_{zz}) &= 0 \,\, ,
\end{align}
\end{subequations}
with $\trace (\epsilon) = 3\epsilon_{zz}$. Thus only the
parameter combination $\tfrac13(a + 2b) - D_d$ can be obtained from
calculated (or measured\cite{Ranvaud1979}) band-edge shifts under
isotropic strain.

\section*{Supplementary Material}

See the supplementary material for tables providing numerical values for
all band parameters and for plots of spin-resolved \LnN{} band structures
calculated for this work.

\section*{Acknowledgments}

We acknowledge funding and support from the MacDiarmid Institute for Advanced Materials
and Nanotechnology. This work utilized the $\mathrm{R\bar{a}poi}$ high-performance computing facility at Victoria University of Wellington for all DFT calculations.
R.~Rizzon-Pallia benefited from the support of the Chair ``Innovative Process \& Materials''
led by l'X - {\'E}cole polytechnique and the Fondation de l'{\'E}cole polytechnique and
sponsored by SAINT-GOBAIN. Work at Argonne was supported by DOE BES under Contract No.\
DE-AC02-06CH11357.

\section*{Author declarations}

\subsection*{Conflict of Interest}
The authors have no conflicts to disclose.

\subsection*{Author Contributions}
\textbf{K. Kneisel:} Conceptualization (equal); Data curation (equal); Formal analysis (equal);
Investigation (lead); Methodology (supporting); Visualization (lead); Writing --- original draft (equal).
\textbf{R. Rizzon-Pallia:} Conceptualization (supporting); Data curation (equal); Formal analysis (equal);
Investigation (supporting); Methodology (supporting); Visualization (supporting); Writing --- review \&
editing (supporting).
\textbf{E. X. M. Trewick:} Data curation (equal); Investigation (supporting); Methodology (equal);
Writing --- review \& editing (supporting).
\textbf{F. Natali:} Conceptualization (supporting); Funding acquisition (lead); Project administration (equal);
Supervision (supporting); Writing --- review \& editing (supporting).
\textbf{R. Winkler:} Conceptualization (equal); Methodology (equal); Writing --- review \& editing (equal).
\textbf{U. Z\"ulicke:} Conceptualization (equal); Methodology (equal); Project administration (equal);
Supervision (lead); Writing --- original draft (equal); Writing --- review \& editing (equal).

\section*{Data availability}
Data and materials beyond those provided here and in the Supplementary Material are available from
K.~Kneisel (\href{mailto:kiersten.kneisel@vuw.ac.nz}{kiersten.kneisel@vuw.ac.nz}) or R.~Rizzon-Pallia
(\href{mailto:romeo.rizzon-pallia@polytechnique.edu}{romeo.rizzon-pallia@polytechnique.edu})
upon reasonable request.


\begin{thebibliography}{57}
\bibitem [{misc-ZS()}]{misc-ZS}%
  \BibitemOpen
  \bibinfo {note} {We follow the convention\cite{Aroyo2014} where the V (S)
  line connects the X point with the W (U) point in the Brillouin zone. See
  Fig.~\ref{fig:GdN_IR}.}\BibitemShut {Stop}%
\bibitem [{misc-excl()}]{misc-excl}%
  \BibitemOpen
  \bibinfo {note} {We omit data points for gapless CeN.}\BibitemShut {Stop}%
\end{thebibliography}
%
%

\cleardoublepage
\setcounter{subsection}{0}
\setcounter{table}{0}
\renewcommand{\thesubsection}{S-\arabic{subsection}}
\renewcommand{\thetable}{S-\Roman{table}}
\begin{widetext}
\setcounter{page}{1}

\section*{SUPPLEMENTARY MATERIAL}

\vspace{-0.3cm}\noindent
\textbf{K.~Kneisel, R.~Rizzon-Pallia, E.X.M.~Trewick, F.~Natali, R.~Winkler, and U.~Z\"ulicke,
\textit{Systematic band-structure parameterization for the lanthanide-nitride series:
Magnetism, spin-orbit coupling and strain}}

\subsection{\LnN{} band parameters}

\noindent
The following tables provide numerical values of all band parameters plotted in the main text.

\begin{table}[h]
\caption{\label{table:bandgap}%
Direct band gap $E_\mathrm{g}^\mathrm{X}$ at the X point and indirect $\Gamma$-X band gap
$E_\mathrm{g}^{\Gamma\text{-}\mathrm{X}}$ for the \LnN{}s. Values are obtained from DFT
calculations with $4f$ electrons in the core with and without spin-orbit (SO) coupling.}
\begin{ruledtabular}
\begin{tabular}{lcccccc}
 & \multicolumn{2}{c}{without SO Coupling} 
 & \multicolumn{2}{c}{with SO Coupling}
 & \multicolumn{2}{c}{difference due to SO} \\
\LnN{} &
$E_\mathrm{g}^{\Gamma\text{-}\mathrm{X}}$ (eV) &
$E_\mathrm{g}^\mathrm{X}$ (eV) &
$E_\mathrm{g}^{\Gamma\text{-}\mathrm{X}}$ (eV) &
$E_\mathrm{g}^\mathrm{X}$ (eV) &
$\Delta E_\mathrm{g}^{\Gamma\text{-}\mathrm{X}}$ (eV) &
$\Delta E_\mathrm{g}^\mathrm{X}$ (eV) \\
\colrule
LaN & 0.98 & 0.90 & 0.92 & 0.77 & 0.06 & 0.13 \\
PrN & 0.99 & 1.00 & 0.92 & 0.86 & 0.07 & 0.14 \\
NdN & 1.05 & 1.14 & 0.98 & 1.00 & 0.07 & 0.15 \\
PmN & 1.08 & 1.21 & 1.01 & 1.06 & 0.07 & 0.15 \\
SmN & 1.09 & 1.26 & 1.02 & 1.10 & 0.07 & 0.16 \\
EuN & 1.14 & 1.36 & 1.07 & 1.19 & 0.08 & 0.16 \\
GdN & 1.19 & 1.47 & 1.12 & 1.31 & 0.08 & 0.17 \\
TbN & 1.20 & 1.52 & 1.12 & 1.34 & 0.08 & 0.18 \\
DyN & 1.27 & 1.64 & 1.19 & 1.46 & 0.08 & 0.18 \\
HoN & 1.32 & 1.74 & 1.23 & 1.55 & 0.09 & 0.19 \\
ErN & 1.34 & 1.81 & 1.25 & 1.61 & 0.09 & 0.19 \\
TmN & 1.40 & 1.91 & 1.31 & 1.71 & 0.09 & 0.20 \\
YbN & 1.48 & 2.03 & 1.39 & 1.83 & 0.09 & 0.20 \\
LuN & 1.55 & 2.15 & 1.46 & 1.95 & 0.10 & 0.21 \\
\colrule
average difference & & & & & 0.07 & 0.16
\end{tabular}
\end{ruledtabular}
\end{table}

\begin{table}[h]
\caption{\label{tab:EM}%
Anisotropic effective masses for the \LnN{} conduction band at X. Values are obtained by
parabolic fits to conduction-band dispersions in X valleys calculated using scalar-relativistic
DFT with $4f$ electrons in the core. $m_0$ denotes the electron mass in vacuum.}
\begin{ruledtabular}
\begin{tabular}{lcc}
\LnN{} & $m_\Delta/m_0$ & $m_\perp/m_0$ \\
\colrule
LaN & 1.252 & 0.243 \\
PrN & 1.260 & 0.236 \\
NdN & 1.268 & 0.243 \\
PmN & 1.269 & 0.242 \\
SmN & 1.265 & 0.239 \\
EuN & 1.268 & 0.241 \\
GdN & 1.273 & 0.245 \\
TbN & 1.265 & 0.241 \\
DyN & 1.268 & 0.245 \\
HoN & 1.268 & 0.247 \\
ErN & 1.260 & 0.244 \\
TmN & 1.262 & 0.246 \\
YbN & 1.264 & 0.250 \\
LuN & 1.264 & 0.253
\end{tabular}
\end{ruledtabular}
\end{table}

\begin{table}[h]
\caption{\label{table:VB}%
Band parameters for the \LnN{} valence band at $\Gamma$. Luttinger parameters $\gamma_j$
were extracted from band structures calculated using scalar-relativistic DFT with $4f$
electrons in the core. The spin-orbit gap $\Delta_0$ was obtained using fully-relativistic
DFT with $4f$ electrons in the core. The exchange splitting $\Delta_\mathrm{xc}^\Gamma$
was determined from scalar-relativistic DFT with $4f$ electrons in valence. No
value for $\Delta_\mathrm{xc}^\Gamma$ could be extracted for EuN because convergence required an unrealistically large $U_f$.}

\begin{ruledtabular}
\begin{tabular}{lccccc}
\LnN{} & $\gamma_1$ & $\gamma_2$ & $\gamma_3$ & $\Delta_0$ (eV) 
       & $\Delta_\mathrm{xc}^\Gamma$ (eV) \\
\colrule
LaN & 2.22 & 0.95 & 0.32 & 0.10 & 0.00\\
PrN & 2.31 & 0.95 & 0.33 & 0.11 & $-0.06$ \\
NdN & 2.47 & 0.95 & 0.37 & 0.11 & $-0.10$ \\
PmN & 2.44 & 0.95 & 0.39 & 0.12 & $-0.24$ \\
SmN & 2.45 & 0.95 & 0.39 & 0.12 & $-0.29$ \\
EuN & 2.52 & 0.94 & 0.40 & 0.13 & --- \\
GdN & 2.46 & 0.95 & 0.43 & 0.13 & 0.61 \\
TbN & 2.55 & 0.95 & 0.42 & 0.14 & 0.58 \\
DyN & 2.49 & 0.94 & 0.45 & 0.14 & 0.48 \\
HoN & 2.55 & 0.94 & 0.46 & 0.15 & 0.51 \\
ErN & 2.59 & 0.93 & 0.48 & 0.15 & 0.51 \\
TmN & 2.57 & 0.93 & 0.48 & 0.16 & 0.48 \\
YbN & 2.61 & 0.93 & 0.50 & 0.16 & $-0.08$ \\
LuN & 2.53 & 0.93 & 0.52 & 0.17 & 0.00
\end{tabular}
\end{ruledtabular}
\end{table}

\begin{table}[h]
\caption{\label{tab:Deformation}%
Deformation potentials for the \LnN{} conduction and valence bands. Values
were extracted by matching predictions of the Bir-Pikus\cite{Bir1974}
Hamiltonians $\mathcal{H}^{\mathrm{X}_j}_\mathrm{BP}$ [Eq.~(\ref{eq:X_BP})] and
$\mathcal{H}^\Gamma_\mathrm{BP}$ [Eq.~(\ref{eq:H_BP})] to strain-induced band
splittings calculated using scalar-relativistic DFT with $4f$ electrons in the core.}
\begin{ruledtabular}
\begin{tabular}{lcccc}
\LnN{} & $a-b$ (eV) & $D_u$ (eV) & $D'_u$ (eV) & $\tfrac13(a+2b)-D_d$ (eV) \\
\colrule
LaN & 1.44 & 2.88 & 1.49 & 1.73 \\
PrN & 1.44 & 2.83 & 1.68 & 1.87 \\
NdN & 1.41 & 2.67 & 1.80 & 1.84 \\
PmN & 1.45 & 2.60 & 1.88 & 1.89 \\
SmN & 1.50 & 2.63 & 1.96 & 2.01 \\
EuN & 1.56 & 2.55 & 2.05 & 2.01 \\
GdN & 1.57 & 2.43 & 2.14 & 2.02 \\
TbN & 1.66 & 2.50 & 2.23 & 2.16 \\
DyN & 1.71 & 2.37 & 2.31 & 2.14 \\
HoN & 1.76 & 2.32 & 2.40 & 2.18 \\
ErN & 1.83 & 2.20 & 2.47 & 2.29 \\
TmN & 1.90 & 2.22 & 2.56 & 2.31 \\
YbN & 1.96 & 2.13 & 2.66 & 2.29 \\
LuN & 2.02 & 2.00 & 2.74 & 2.30
\end{tabular}
\end{ruledtabular}
\end{table}

\cleardoublepage
\subsection{Band structures of the \LnN{}s}

\noindent
Here we present the \LnN{} band structures that were calculated for the present work using
scalar-relativistic DFT with $4f$ electrons in valence. These differ from previous
results\cite{Larson2007} by the applied method (GGA+$U$) and adjustments to the Hubbard $U$ to
reproduce more recent, robust experimental band gaps. EuN could not be treated because convergence
required an unrealistically large $U_f$, preventing comparison with the rest of the series and
resulting in a majority-spin valence band nearly $1\,$eV above the Fermi level. In all the plots
below, majority-spin (minority-spin) bands are indicated by solid red (dashed blue) curves.

\vspace{1cm}
\begin{figure}[h]
\includegraphics[width=0.49\linewidth]{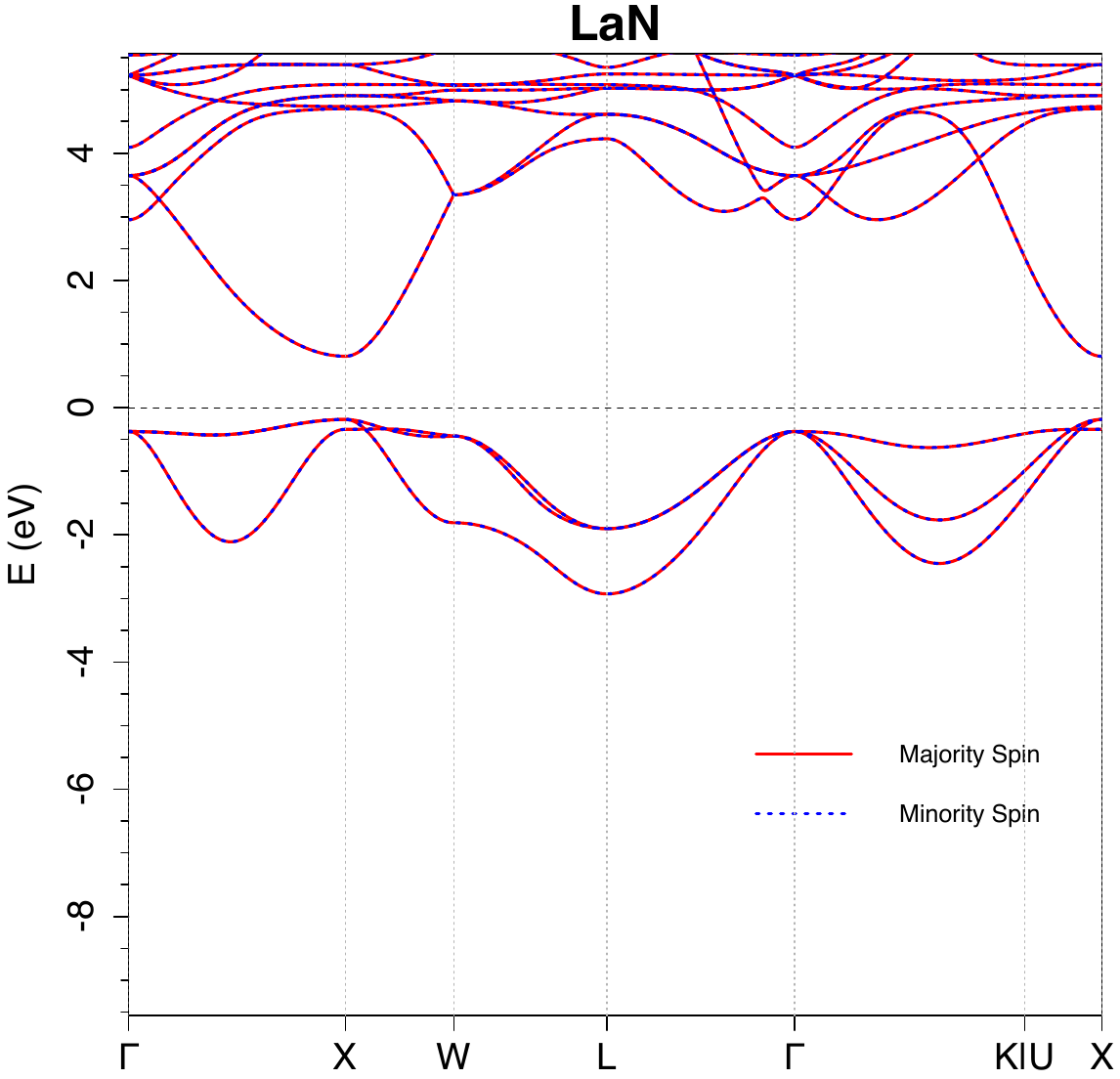}\hfill
\includegraphics[width=0.49\linewidth]{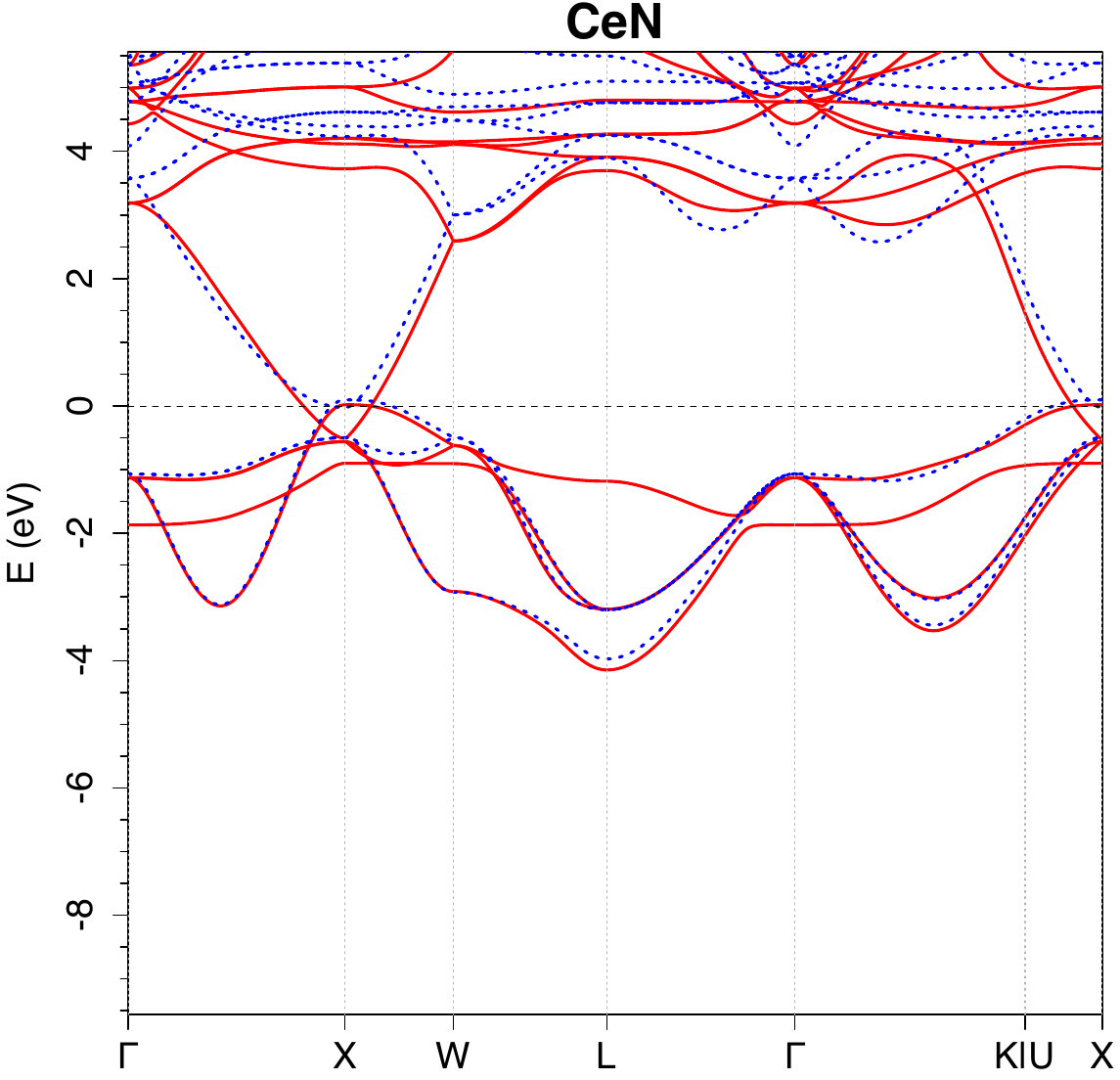}
\\[1cm]
\includegraphics[width=0.49\linewidth]{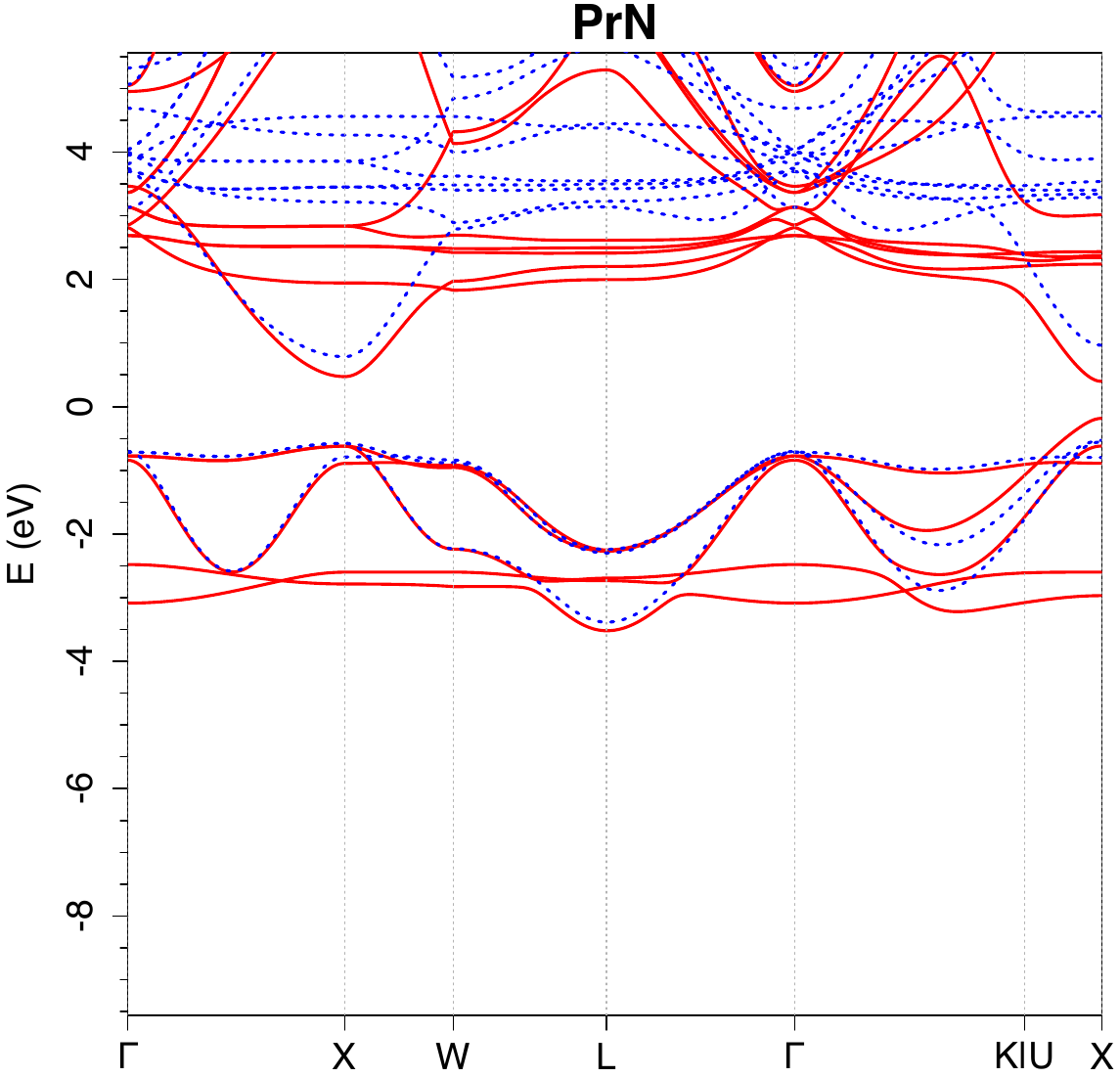}\hfill
\includegraphics[width=0.49\linewidth]{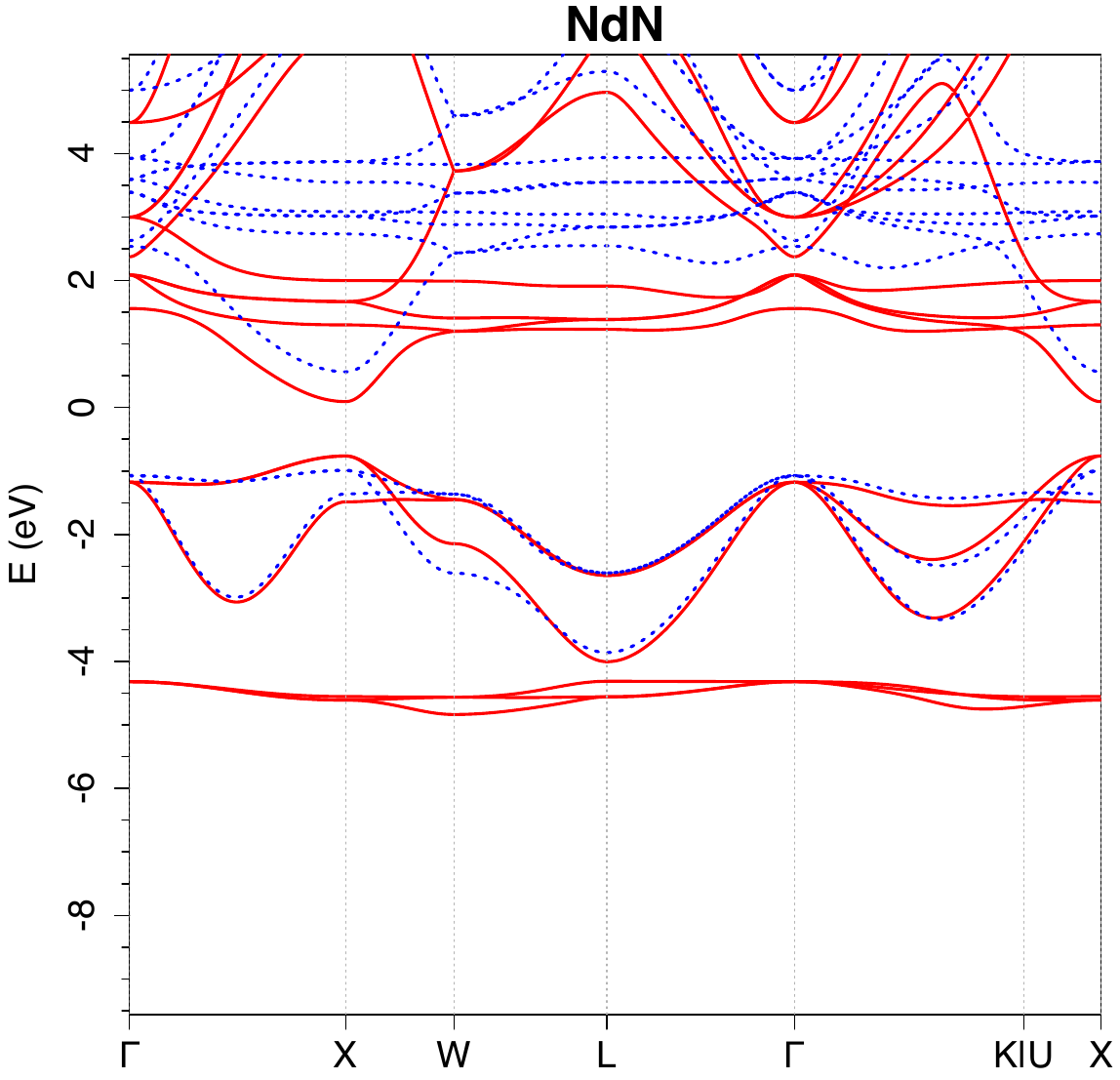}
\end{figure}

\begin{figure}[h]
\includegraphics[width=0.49\linewidth]{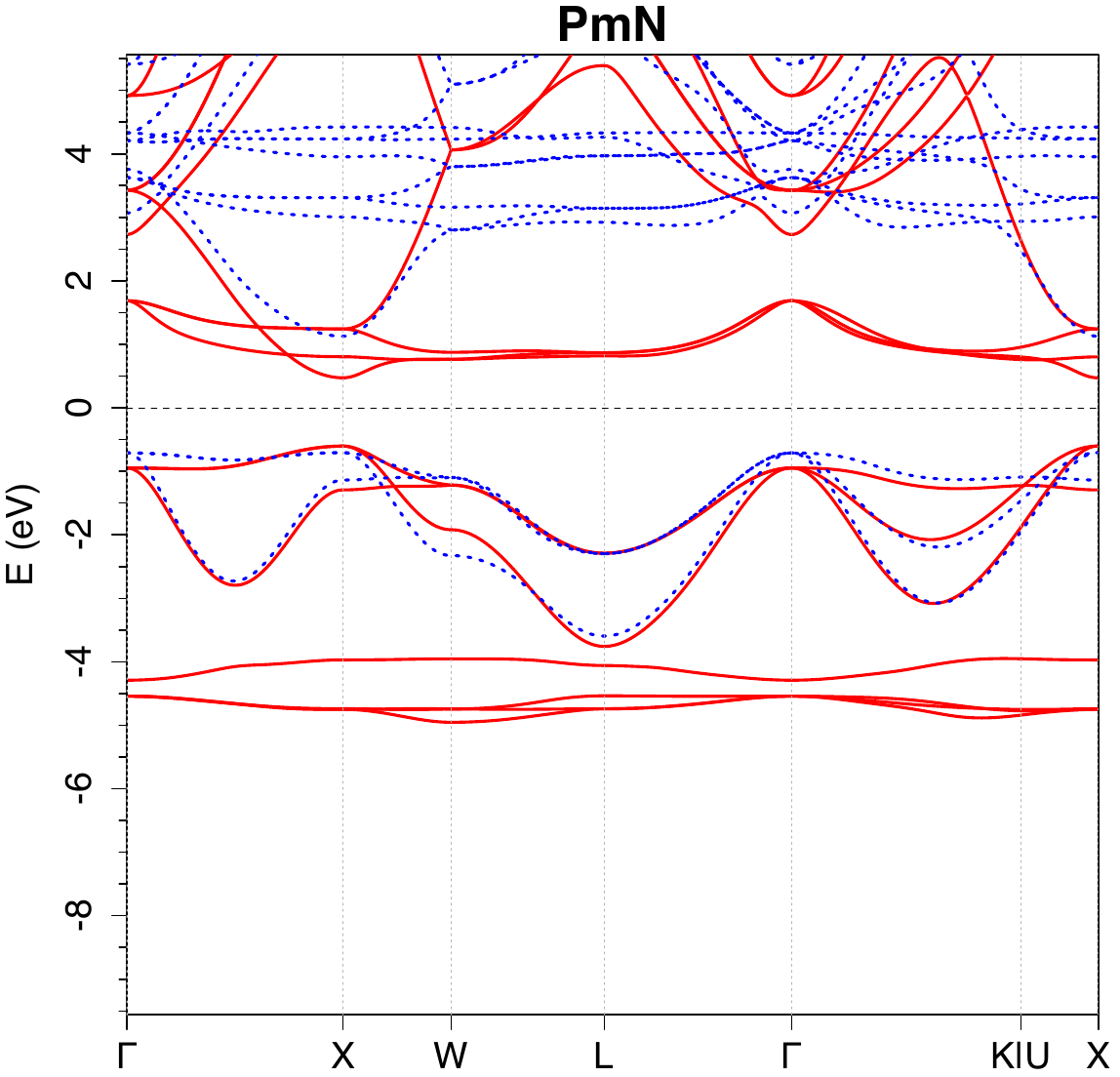}\hfill
\includegraphics[width=0.49\linewidth]{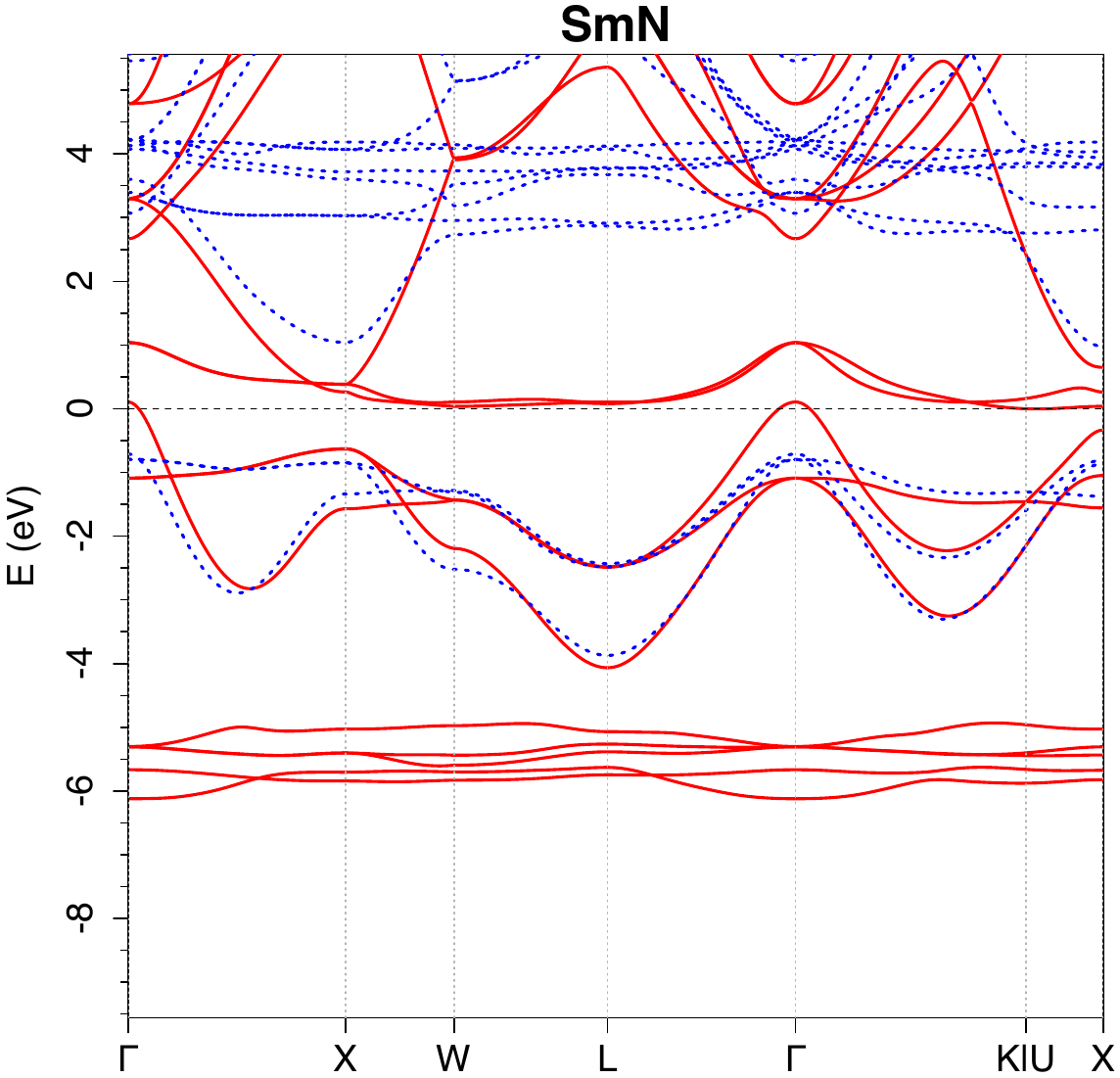}\\[1cm]
\includegraphics[width=0.49\linewidth]{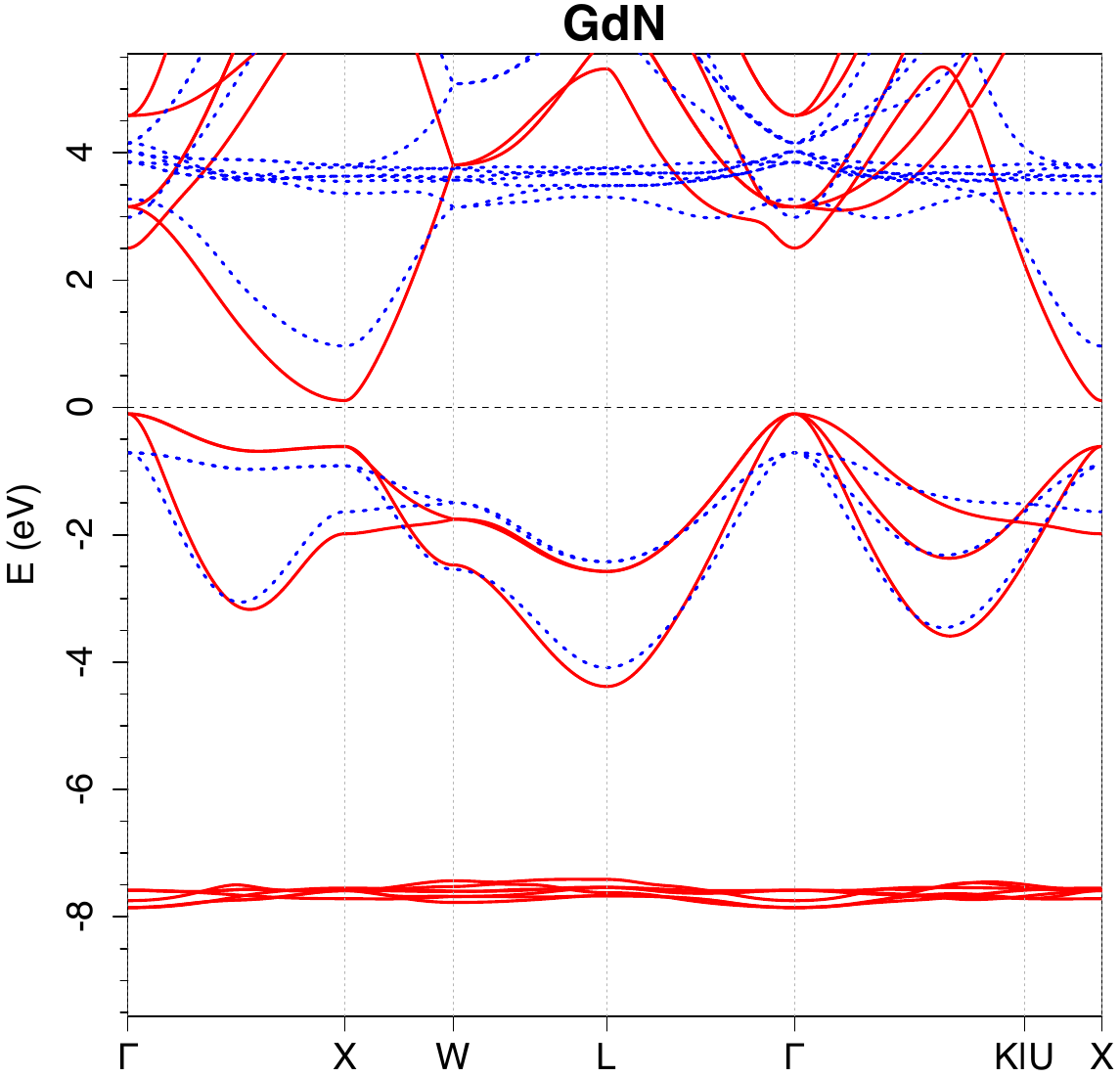}\hfill
\includegraphics[width=0.49\linewidth]{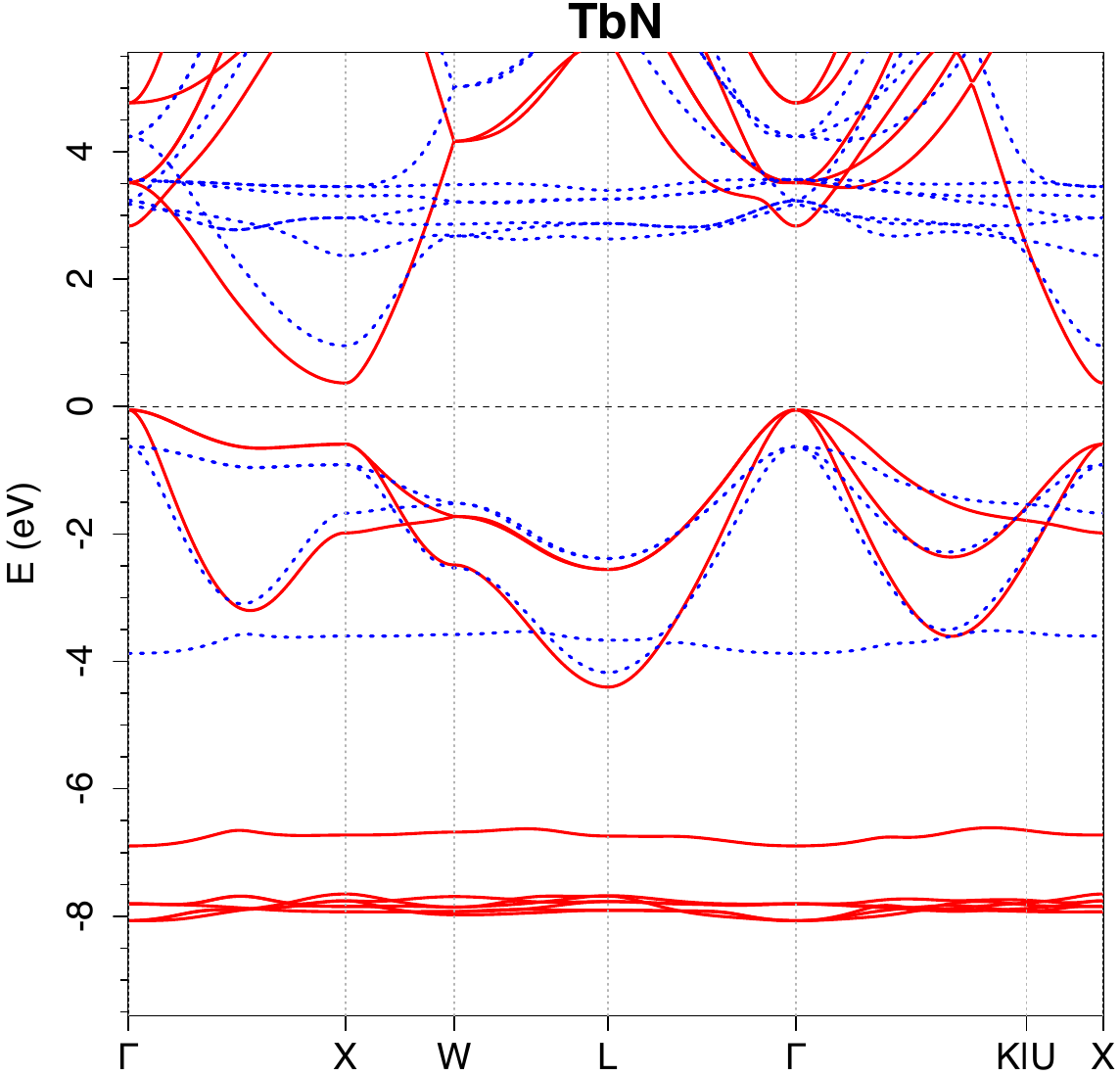}
\end{figure}

\begin{figure}[h]
\includegraphics[width=0.49\linewidth]{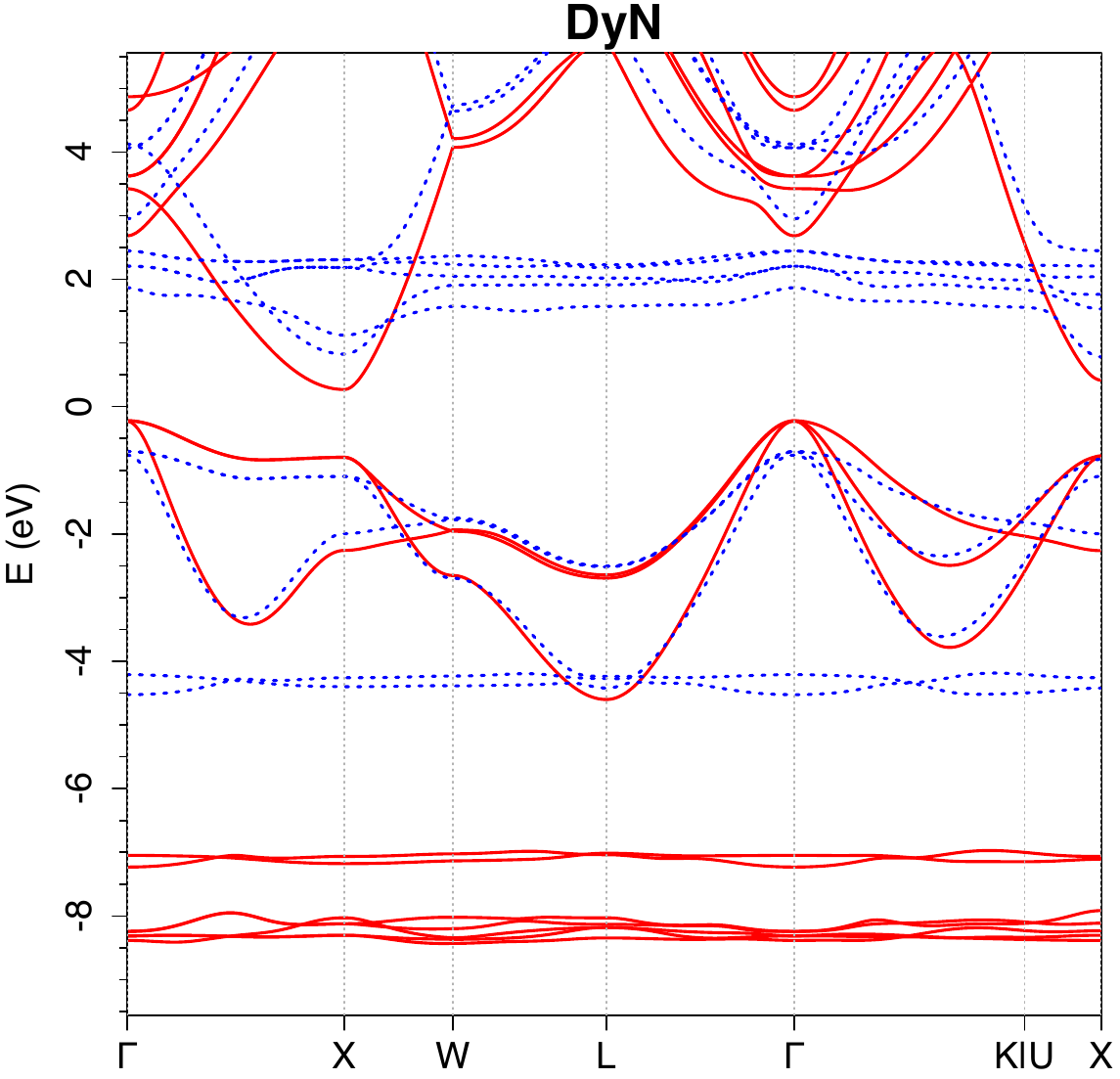}\hfill
\includegraphics[width=0.49\linewidth]{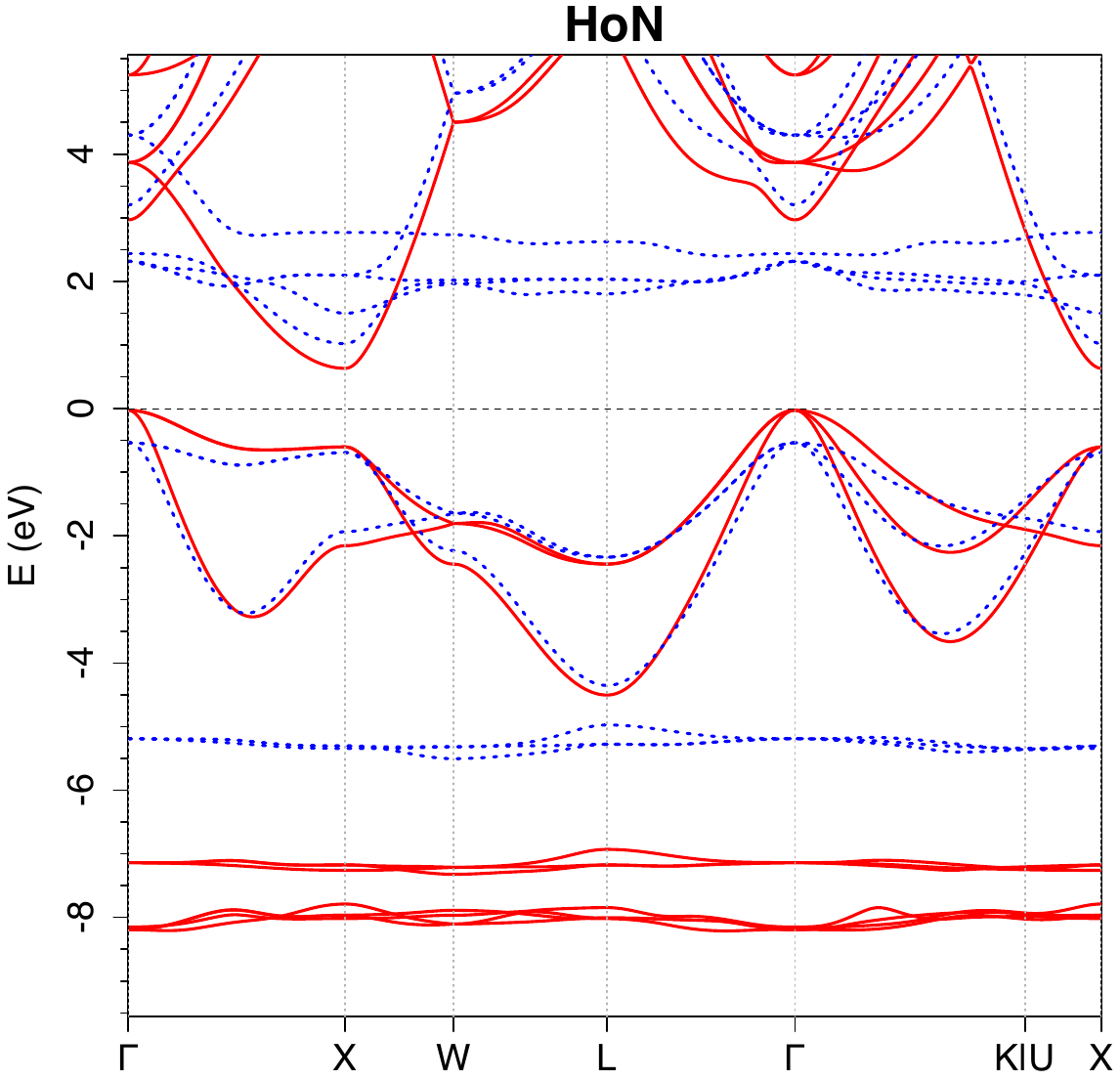}\\[1cm]
\includegraphics[width=0.49\linewidth]{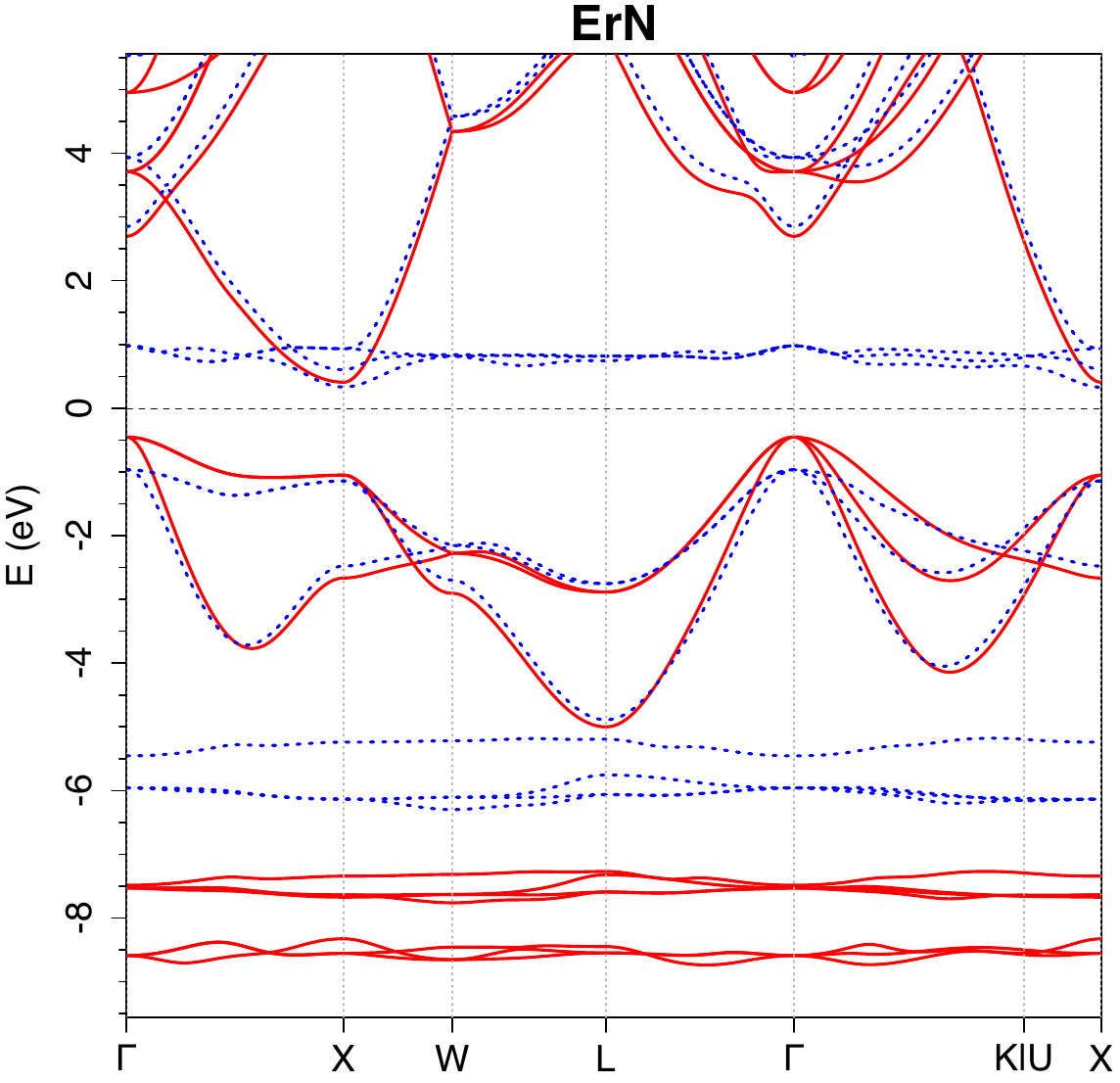}\hfill
\includegraphics[width=0.49\linewidth]{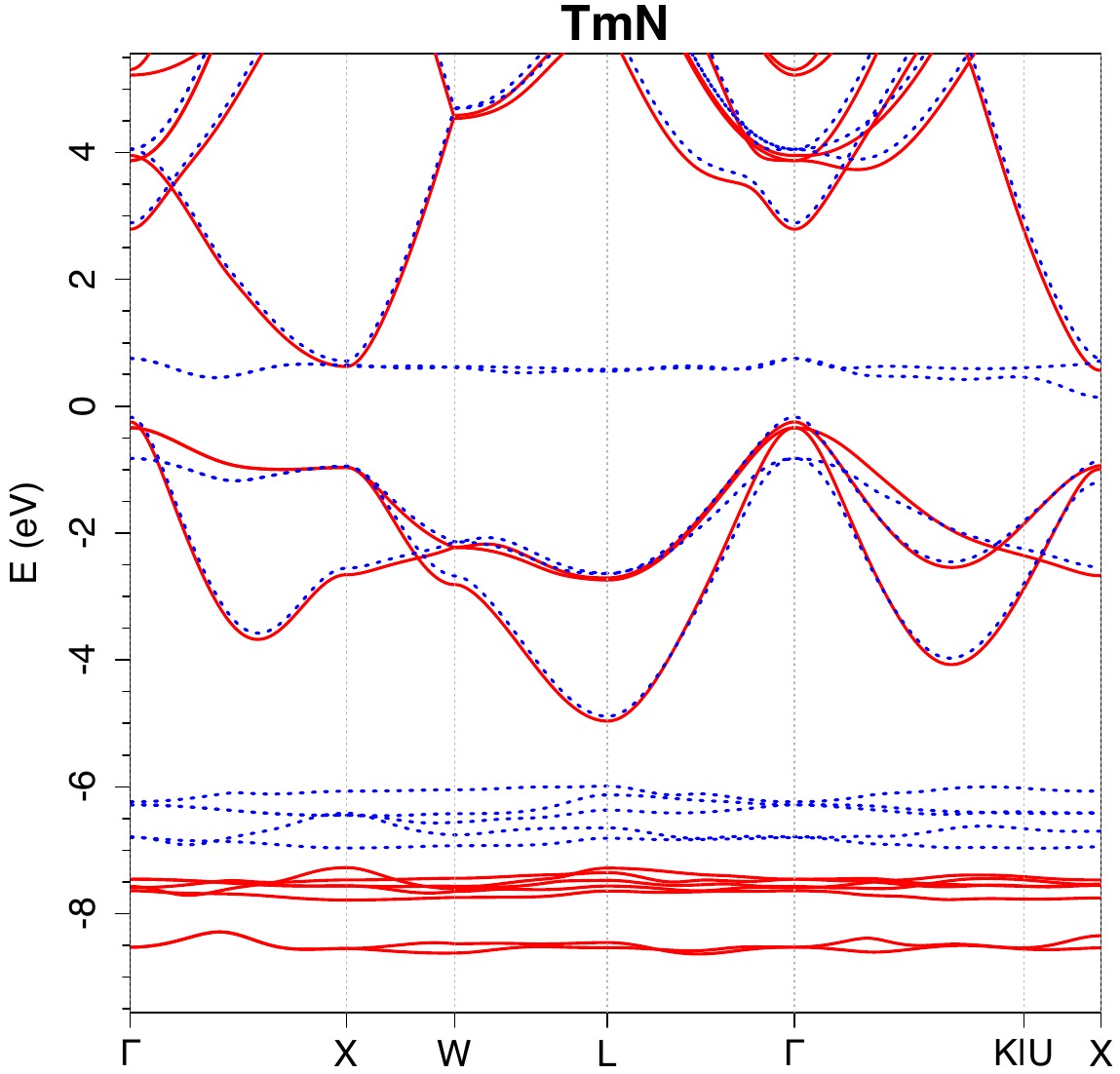}
\end{figure}

\begin{figure}[h]
\includegraphics[width=0.49\linewidth]{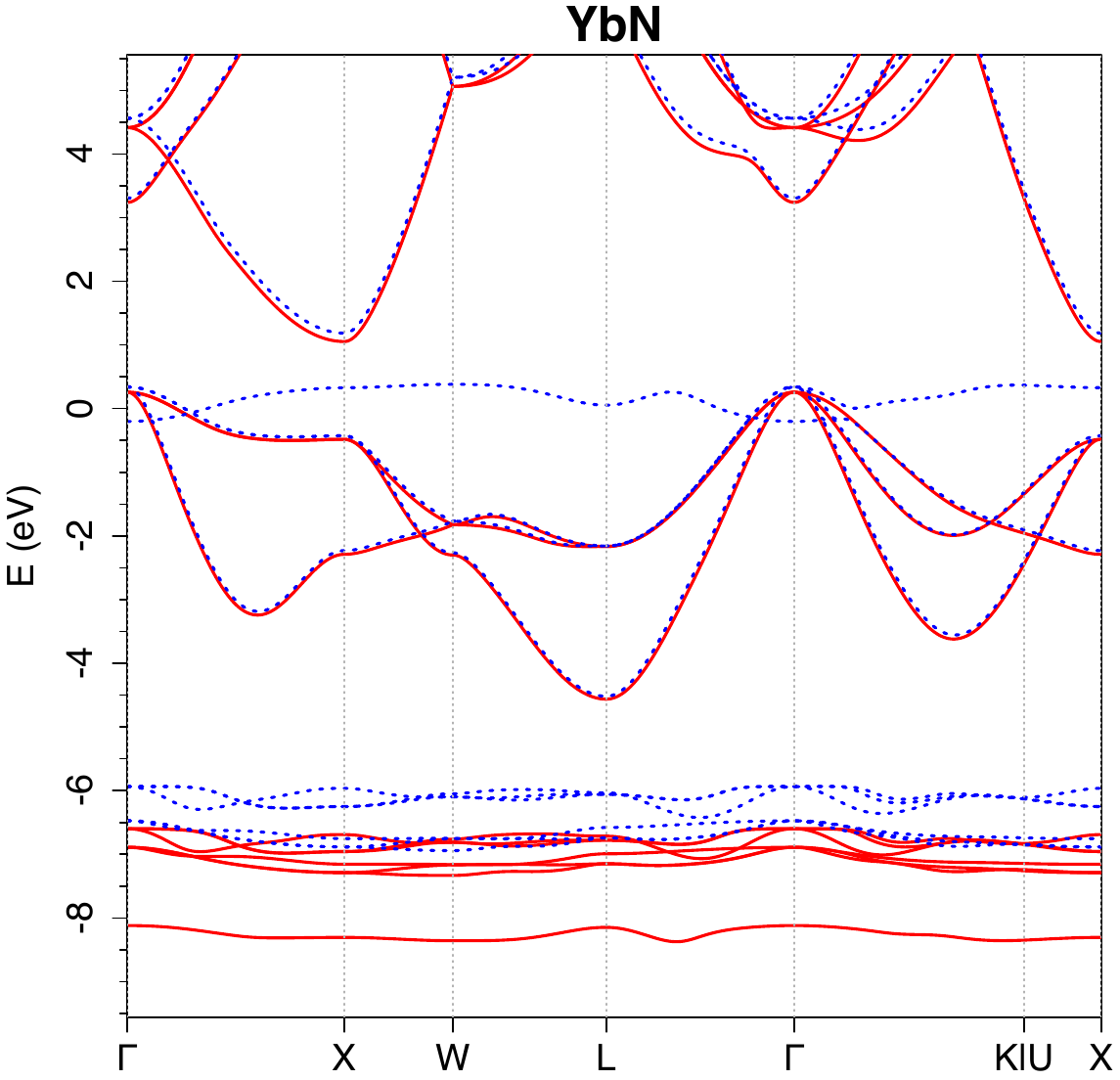}\hfill
\includegraphics[width=0.49\linewidth]{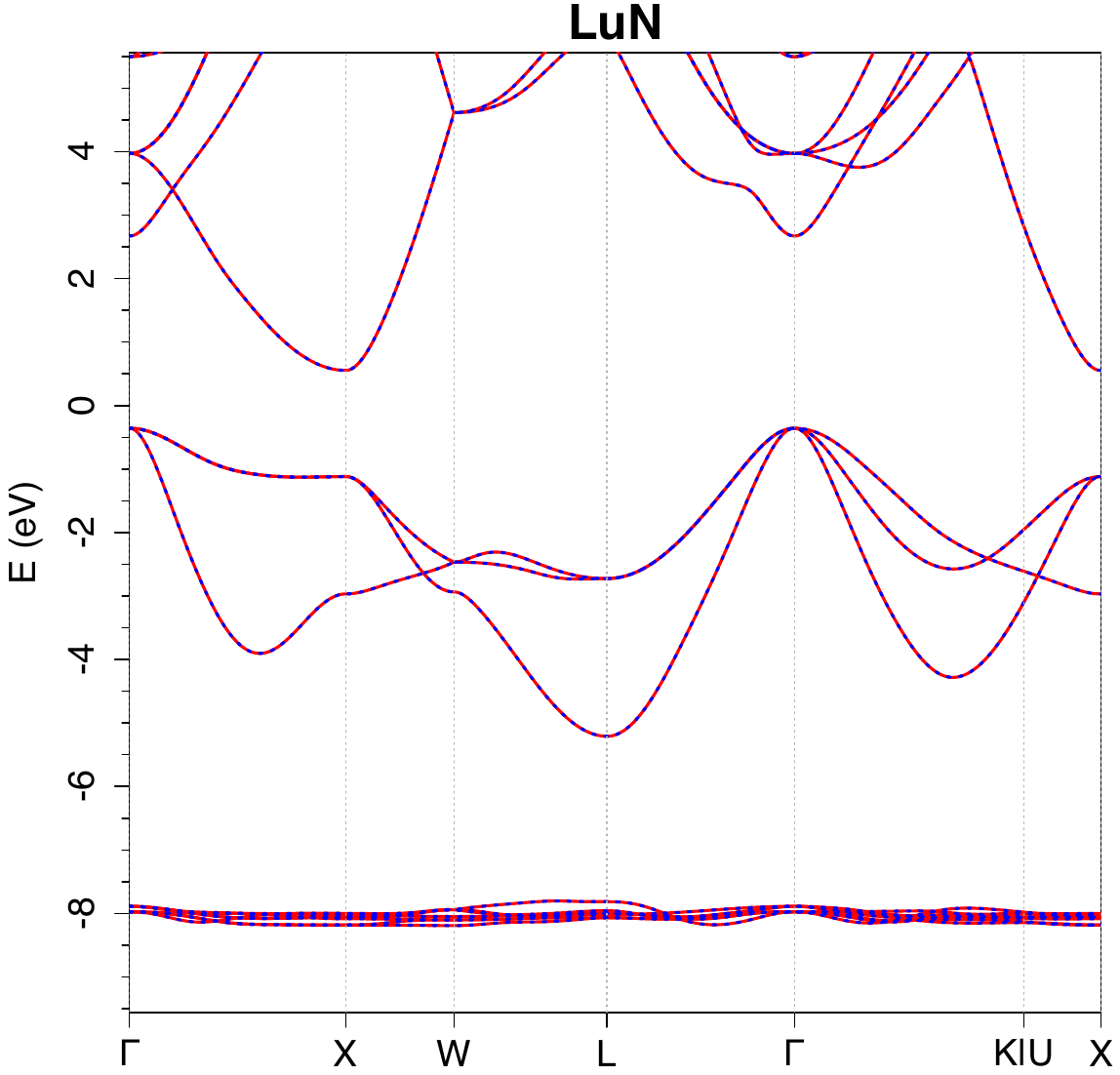}
\end{figure}

\cleardoublepage
\end{widetext}

\end{document}